\documentclass[11pt]{article}
\usepackage[T1]{fontenc}
\usepackage{lmodern}
\usepackage[margin=1in]{geometry}
\usepackage{amsmath}
\usepackage{tabularx}
\usepackage[table]{xcolor}
\usepackage{booktabs}
\usepackage{pdflscape}
\usepackage{iftex}
\ifPDFTeX\usepackage{microtype}\fi
\usepackage{graphicx}
\usepackage{listings}
\usepackage{caption}
\usepackage[numbers,sort&compress]{natbib}
\usepackage{tikz}
\usetikzlibrary{arrows.meta,positioning}
\usepackage[hidelinks]{hyperref}
\definecolor{mammoInk}{HTML}{183047}
\definecolor{mammoText}{HTML}{30465D}
\definecolor{mammoAccent}{HTML}{22566B}
\definecolor{mammoLine}{HTML}{9DB0C1}
\definecolor{mammoTint}{HTML}{F4F7FA}
\definecolor{mammoCpa}{HTML}{6D28D9}
\definecolor{mammoCea}{HTML}{1D4ED8}
\definecolor{mammoCta}{HTML}{047857}

\makeatletter
\renewcommand\section{\@startsection{section}{1}{\z@}%
  {-3.5ex \@plus -1ex \@minus -.2ex}{2.3ex \@plus .2ex}%
  {\normalfont\Large\bfseries\color{mammoInk}}}
\renewcommand\subsection{\@startsection{subsection}{2}{\z@}%
  {-3.25ex \@plus -1ex \@minus -.2ex}{1.5ex \@plus .2ex}%
  {\normalfont\large\bfseries\color{mammoInk}}}
\makeatother

\lstdefinestyle{mammoListing}{
  captionpos=t, basicstyle=\small\ttfamily\color{mammoInk},
  columns=fullflexible, keepspaces=true, showstringspaces=false,
  backgroundcolor=\color{mammoTint}, frame=single, rulecolor=\color{mammoLine},
  framesep=6pt, xleftmargin=6.4pt, xrightmargin=6.4pt
}
\arrayrulecolor{mammoLine}
\newcommand{\tableheading}[2][mammoInk]{\textbf{\textcolor{#1}{#2}}}
\newcolumntype{L}[1]{>{\raggedright\arraybackslash}p{#1}}
\newcolumntype{Y}{>{\raggedright\arraybackslash}X}
\newcommand{\mammotablayout}{%
  \small
  \setlength{\tabcolsep}{7pt}%
  \renewcommand{\arraystretch}{1.2}%
}

\newcommand{\nil}{\texttt{NIL}}
\newcommand{\unknown}{\texttt{UNKNOWN}}
\newcommand{\mammowikidataid}[2][]{%
  \href{https://www.wikidata.org/wiki/#1#2}{\textcolor{mammoAccent}{\texttt{#2}}}}
\newcommand{\mammotabalpha}{MammoTab 2026 (v3.0 alpha)}
\newcommand{\papertitle}{Tracing Semantic Table Annotations at Scale with MammoTab 2026}
\title{\textcolor{mammoInk}{\textbf{\papertitle}}}
\author{Marco Cremaschi\\[0.35em]
  \small Department of Informatics, Systems and Communication (DISCo)\\
  \small University of Milano-Bicocca, Milan, Italy}
\date{}
\hypersetup{pdftitle={\papertitle},pdfauthor={Marco Cremaschi}}

\expandafter\def\csname mt@CEA\endcsname{67,554,092}
\expandafter\def\csname mt@CEA_pct\endcsname{41.16\%}
\expandafter\def\csname mt@CPA\endcsname{524,932}
\expandafter\def\csname mt@CTA\endcsname{8,556,583}
\expandafter\def\csname mt@P102_full\endcsname{27.6}
\expandafter\def\csname mt@P102_half\endcsname{76.5}
\expandafter\def\csname mt@P102_total\endcsname{22,565}
\expandafter\def\csname mt@P118_full\endcsname{19.3}
\expandafter\def\csname mt@P118_half\endcsname{52.9}
\expandafter\def\csname mt@P118_total\endcsname{20,702}
\expandafter\def\csname mt@P131_full\endcsname{26.5}
\expandafter\def\csname mt@P131_half\endcsname{75.2}
\expandafter\def\csname mt@P131_total\endcsname{28,212}
\expandafter\def\csname mt@P175\endcsname{65,107}
\expandafter\def\csname mt@P175_full\endcsname{1.2}
\expandafter\def\csname mt@P175_half\endcsname{70.8}
\expandafter\def\csname mt@P175_kept\endcsname{757}
\expandafter\def\csname mt@P175_pct\endcsname{1.16\%}
\expandafter\def\csname mt@P175_total\endcsname{65,107}
\expandafter\def\csname mt@P17_full\endcsname{27.1}
\expandafter\def\csname mt@P17_half\endcsname{73.6}
\expandafter\def\csname mt@P17_total\endcsname{17,172}
\expandafter\def\csname mt@P3450_full\endcsname{26.8}
\expandafter\def\csname mt@P3450_half\endcsname{63.3}
\expandafter\def\csname mt@P3450_total\endcsname{30,676}
\expandafter\def\csname mt@P361_full\endcsname{34.3}
\expandafter\def\csname mt@P361_half\endcsname{78.3}
\expandafter\def\csname mt@P361_total\endcsname{42,175}
\expandafter\def\csname mt@P5138_full\endcsname{24.5}
\expandafter\def\csname mt@P5138_half\endcsname{90.9}
\expandafter\def\csname mt@P5138_total\endcsname{18,529}
\expandafter\def\csname mt@P54\endcsname{43,454}
\expandafter\def\csname mt@P54_full\endcsname{36.0}
\expandafter\def\csname mt@P54_half\endcsname{86.3}
\expandafter\def\csname mt@P54_kept\endcsname{15,628}
\expandafter\def\csname mt@P54_pct\endcsname{35.96\%}
\expandafter\def\csname mt@P54_total\endcsname{43,454}
\expandafter\def\csname mt@P57_full\endcsname{8.0}
\expandafter\def\csname mt@P57_half\endcsname{58.8}
\expandafter\def\csname mt@P57_total\endcsname{18,305}
\expandafter\def\csname mt@Q5\endcsname{522,409}
\expandafter\def\csname mt@Q5_kept\endcsname{516,070}
\expandafter\def\csname mt@Q5_pct\endcsname{98.79\%}
\expandafter\def\csname mt@alias_n\endcsname{335}
\expandafter\def\csname mt@audiovisual_all\endcsname{6,975}
\expandafter\def\csname mt@audiovisual_any\endcsname{13}
\expandafter\def\csname mt@bidirectional\endcsname{37,542}
\expandafter\def\csname mt@cells\endcsname{164,124,568}
\expandafter\def\csname mt@classes\endcsname{7,269}
\expandafter\def\csname mt@clear_tables\endcsname{1,496,619}
\expandafter\def\csname mt@columns\endcsname{8,556,583}
\expandafter\def\csname mt@cpa_all_row\endcsname{524,932 & 100.00\% & 525 & 58.46\% & 0.000}
\expandafter\def\csname mt@cpa_discarded_pct\endcsname{27.12\%}
\expandafter\def\csname mt@cpa_full_row\endcsname{122,902 & 23.41\% & 303 & 54.91\% & 0.234}
\expandafter\def\csname mt@cpa_half_five_row\endcsname{287,590 & 54.79\% & 408 & 58.36\% & 0.109}
\expandafter\def\csname mt@cpa_half_row\endcsname{382,558 & 72.88\% & 454 & 59.00\% & 0.068}
\expandafter\def\csname mt@cpa_lost_mass_pct\endcsname{0.06\%}
\expandafter\def\csname mt@cpa_lost_singletons\endcsname{38}
\expandafter\def\csname mt@cpa_page_loss\endcsname{30.66}
\expandafter\def\csname mt@cpa_quarter_row\endcsname{459,863 & 87.60\% & 489 & 58.54\% & 0.038}
\expandafter\def\csname mt@cpa_record_loss\endcsname{25.71}
\expandafter\def\csname mt@cpa_record_ratio\endcsname{2.76}
\expandafter\def\csname mt@cpa_vocab_loss\endcsname{13.52\%}
\expandafter\def\csname mt@cta_all_row\endcsname{1,903,853 & 100.00\% & 7,269 & 53.43\% & 0.000}
\expandafter\def\csname mt@cta_any_row\endcsname{1,769,607 & 92.95\% & 6,713 & 57.35\% & 0.062}
\expandafter\def\csname mt@cta_discarded_pct\endcsname{22.89\%}
\expandafter\def\csname mt@cta_full_row\endcsname{760,373 & 39.94\% & 4,383 & 64.49\% & 0.224}
\expandafter\def\csname mt@cta_lost_mass_pct\endcsname{3.02\%}
\expandafter\def\csname mt@cta_lost_singletons\endcsname{407}
\expandafter\def\csname mt@cta_page_loss\endcsname{549.25}
\expandafter\def\csname mt@cta_record_loss\endcsname{495.89}
\expandafter\def\csname mt@cta_record_ratio\endcsname{2.42}
\expandafter\def\csname mt@cta_threshold_row\endcsname{1,468,143 & 77.11\% & 6,071 & 64.77\% & 0.173}
\expandafter\def\csname mt@cta_vocab_loss\endcsname{16.48\%}
\expandafter\def\csname mt@dev_canonical_row\endcsname{3,254,420 & 5,217 & 99.84\% & 586,802}
\expandafter\def\csname mt@dev_person_row\endcsname{434,675 & 216 & 99.95\% & 155,088}
\expandafter\def\csname mt@dev_selected_row\endcsname{2,551,999 & 1,551 & 99.94\% & 212,785}
\expandafter\def\csname mt@dev_tables\endcsname{1,310,602}
\expandafter\def\csname mt@dev_two_canonical_row\endcsname{2,117,324 & 1,335 & 99.94\% & 57,697}
\expandafter\def\csname mt@dev_unanimous_row\endcsname{6,900,914 & 188,781 & 97.26\% & 1,128,393}
\expandafter\def\csname mt@different_pct\endcsname{95.56\%}
\expandafter\def\csname mt@direct_below\endcsname{301,464}
\expandafter\def\csname mt@direct_none\endcsname{134,246}
\expandafter\def\csname mt@distinct_items\endcsname{3,445,429}
\expandafter\def\csname mt@dup_cross\endcsname{4,271}
\expandafter\def\csname mt@dup_groups\endcsname{12,363}
\expandafter\def\csname mt@dup_tables\endcsname{38,497}
\expandafter\def\csname mt@dup_variant\endcsname{1,992}
\expandafter\def\csname mt@fills_pct\endcsname{1.24\%}
\expandafter\def\csname mt@flag_header_row\endcsname{18,375}
\expandafter\def\csname mt@flag_repeat_opposed\endcsname{9}
\expandafter\def\csname mt@flag_total\endcsname{18,387}
\expandafter\def\csname mt@flag_unparsed\endcsname{3}
\expandafter\def\csname mt@items\endcsname{43,244,466}
\expandafter\def\csname mt@items_pct\endcsname{64.01\%}
\expandafter\def\csname mt@lost_classes\endcsname{1,198}
\expandafter\def\csname mt@lost_properties\endcsname{71}
\expandafter\def\csname mt@nil\endcsname{2,600,406}
\expandafter\def\csname mt@phase\endcsname{356}
\expandafter\def\csname mt@properties\endcsname{525}
\expandafter\def\csname mt@removed_cpa\endcsname{1,964}
\expandafter\def\csname mt@review_only\endcsname{131,420}
\expandafter\def\csname mt@review_tables\endcsname{54}
\expandafter\def\csname mt@reviewed_cells\endcsname{122}
\expandafter\def\csname mt@rows\endcsname{31,985,741}
\expandafter\def\csname mt@same_header_all_agree\endcsname{8,891}
\expandafter\def\csname mt@same_header_witnessed\endcsname{8,948}
\expandafter\def\csname mt@selected_fills\endcsname{263,397}
\expandafter\def\csname mt@sens_agreement\endcsname{99.94\%}
\expandafter\def\csname mt@sens_attempts\endcsname{628,073}
\expandafter\def\csname mt@sens_miss\endcsname{389}
\expandafter\def\csname mt@sens_pages\endcsname{11}
\expandafter\def\csname mt@single_classes\endcsname{1,929}
\expandafter\def\csname mt@single_properties\endcsname{78}
\expandafter\def\csname mt@tables\endcsname{1,640,075}
\expandafter\def\csname mt@tables_with_cpa_pct\endcsname{18.52\%}
\expandafter\def\csname mt@tables_with_fills\endcsname{39,485}
\expandafter\def\csname mt@targets\endcsname{76,635,607}
\expandafter\def\csname mt@test_agreement\endcsname{99.94\%}
\expandafter\def\csname mt@test_attempts\endcsname{628,585}
\expandafter\def\csname mt@test_canonical_n\endcsname{627,976}
\expandafter\def\csname mt@test_canonical_row\endcsname{800,122 & 1,339 & 99.83\% & 140,231}
\expandafter\def\csname mt@test_canonical_share\endcsname{99.90\%}
\expandafter\def\csname mt@test_covered\endcsname{34.83\%}
\expandafter\def\csname mt@test_other_agreement\endcsname{36.12\%}
\expandafter\def\csname mt@test_other_match\endcsname{220}
\expandafter\def\csname mt@test_other_n\endcsname{609}
\expandafter\def\csname mt@test_person_predictions\endcsname{17.36\%}
\expandafter\def\csname mt@test_person_row\endcsname{109,103 & 89 & 99.92\% & 37,949}
\expandafter\def\csname mt@test_person_transfers\endcsname{74.98\%}
\expandafter\def\csname mt@test_repeated\endcsname{1,804,879}
\expandafter\def\csname mt@test_selected_fills\endcsname{50,612}
\expandafter\def\csname mt@test_selected_match\endcsname{628,196}
\expandafter\def\csname mt@test_selected_row\endcsname{628,585 & 389 & 99.94\% & 50,612}
\expandafter\def\csname mt@test_tables\endcsname{329,473}
\expandafter\def\csname mt@test_two_canonical_row\endcsname{519,482 & 300 & 99.94\% & 12,663}
\expandafter\def\csname mt@test_unanimous_covered\endcsname{94.07\%}
\expandafter\def\csname mt@test_unanimous_row\endcsname{1,697,906 & 48,275 & 97.16\% & 277,351}
\expandafter\def\csname mt@text_only_witnessed\endcsname{13,510}
\expandafter\def\csname mt@threshold_with_copies_only\endcsname{204}
\expandafter\def\csname mt@two_pairs_pct\endcsname{10.65\%}
\expandafter\def\csname mt@typed\endcsname{1,903,853}
\expandafter\def\csname mt@typed_pct\endcsname{22.25\%}
\expandafter\def\csname mt@unknown\endcsname{21,709,220}
\expandafter\def\csname mt@unknown_unlinked_pct\endcsname{96.94\%}
\expandafter\def\csname mt@unordered\endcsname{487,390}
\expandafter\def\csname mt@untyped\endcsname{6,652,730}
\expandafter\def\csname mt@warn_tables\endcsname{12,036}
\expandafter\def\csname mt@with_caption\endcsname{220,640}
\expandafter\def\csname mt@with_header\endcsname{1,548,302}
\expandafter\def\csname mt@added_existing\endcsname{4}
\expandafter\def\csname mt@admissions\endcsname{2}
\expandafter\def\csname mt@aliases\endcsname{4}
\expandafter\def\csname mt@all_insufficient\endcsname{948}
\expandafter\def\csname mt@annotation_threshold\endcsname{104}
\expandafter\def\csname mt@candidate_tables\endcsname{985}
\expandafter\def\csname mt@checkpoint\endcsname{1,717,199}
\expandafter\def\csname mt@confirmed\endcsname{213}
\expandafter\def\csname mt@conflicts\endcsname{2,183}
\expandafter\def\csname mt@corr_excluded\endcsname{2}
\expandafter\def\csname mt@corr_headers\endcsname{588}
\expandafter\def\csname mt@corr_removed\endcsname{242}
\expandafter\def\csname mt@corr_seconds\endcsname{222.94}
\expandafter\def\csname mt@corr_tables\endcsname{753}
\expandafter\def\csname mt@corr_workers\endcsname{5}
\expandafter\def\csname mt@delta_items\endcsname{234}
\expandafter\def\csname mt@delta_pp\endcsname{0.000323}
\expandafter\def\csname mt@delta_typed\endcsname{11}
\expandafter\def\csname mt@distinct_prompts\endcsname{167}
\expandafter\def\csname mt@excluded\endcsname{77,124}
\expandafter\def\csname mt@export_time\endcsname{6~min 9~s}
\expandafter\def\csname mt@extraction_or_filter\endcsname{3}
\expandafter\def\csname mt@gguf_delta_items\endcsname{217}
\expandafter\def\csname mt@gguf_items\endcsname{43,244,449}
\expandafter\def\csname mt@gguf_typed\endcsname{1,903,852}
\expandafter\def\csname mt@historical_titles\endcsname{749}
\expandafter\def\csname mt@initial_time\endcsname{20~h 36~min 44~s}
\expandafter\def\csname mt@input_gb\endcsname{150.84}
\expandafter\def\csname mt@later_titles\endcsname{1,434}
\expandafter\def\csname mt@layout\endcsname{32,669}
\expandafter\def\csname mt@lit_cols\endcsname{3,439,870}
\expandafter\def\csname mt@markup\endcsname{710}
\expandafter\def\csname mt@ne_cols\endcsname{5,116,713}
\expandafter\def\csname mt@no_items\endcsname{12,349}
\expandafter\def\csname mt@off_candidate_tables\endcsname{983}
\expandafter\def\csname mt@off_cea\endcsname{67,554,067}
\expandafter\def\csname mt@off_cta\endcsname{8,556,573}
\expandafter\def\csname mt@off_excluded\endcsname{77,124}
\expandafter\def\csname mt@off_items\endcsname{43,244,232}
\expandafter\def\csname mt@off_linked\endcsname{664,870}
\expandafter\def\csname mt@off_multiple\endcsname{1,203}
\expandafter\def\csname mt@off_replayed\endcsname{43,742}
\expandafter\def\csname mt@off_rescreened\endcsname{1,008}
\expandafter\def\csname mt@off_reviewed\endcsname{73}
\expandafter\def\csname mt@off_tables\endcsname{1,640,073}
\expandafter\def\csname mt@off_typed\endcsname{1,903,842}
\expandafter\def\csname mt@ratio_one\endcsname{1.67}
\expandafter\def\csname mt@ratio_two\endcsname{1.95}
\expandafter\def\csname mt@rule_assignments\endcsname{230}
\expandafter\def\csname mt@rule_qids\endcsname{23}
\expandafter\def\csname mt@rules_time\endcsname{8~min 38~s}
\expandafter\def\csname mt@screen_tables\endcsname{1,640,075}
\expandafter\def\csname mt@screened\endcsname{1,178}
\expandafter\def\csname mt@screened_common\endcsname{1,174}
\expandafter\def\csname mt@screened_reconsidered\endcsname{4}
\expandafter\def\csname mt@too_few_items\endcsname{31,289}
\expandafter\def\csname mt@verify_seconds\endcsname{107.62}
\expandafter\def\csname mt@veto\endcsname{17}
\expandafter\def\csname mt@xml_changed\endcsname{16}
\expandafter\def\csname mt@xml_columns\endcsname{18}
\expandafter\def\csname mt@xml_compared\endcsname{580}
\expandafter\def\csname mt@xml_constant\endcsname{12}
\expandafter\def\csname mt@xml_items\endcsname{33}
\expandafter\def\csname mt@xml_matched\endcsname{564}
\expandafter\def\csname mt@xml_sparse\endcsname{6}
\expandafter\def\csname mt@display_coverage\endcsname{74.23\%}
\expandafter\def\csname mt@display_extra\endcsname{711,141}
\expandafter\def\csname mt@display_extra_agreement\endcsname{27.14\%}
\expandafter\def\csname mt@either_accepted\endcsname{72}
\expandafter\def\csname mt@flag_capital_row\endcsname{679 & 674 & 473 & 103}
\expandafter\def\csname mt@flag_citizen_row\endcsname{22 & 10 & 2 & 0}
\expandafter\def\csname mt@flag_venue_row\endcsname{120 & 98 & 71 & 12}
\expandafter\def\csname mt@fresh_changes\endcsname{7}
\expandafter\def\csname mt@fresh_original_diff\endcsname{2}
\expandafter\def\csname mt@last_CEA_assigned\endcsname{\(-8\)}
\expandafter\def\csname mt@last_CTA_assigned\endcsname{\(0\)}
\expandafter\def\csname mt@last_answers\endcsname{222}
\expandafter\def\csname mt@last_gained\endcsname{2}
\expandafter\def\csname mt@last_lost\endcsname{10}
\expandafter\def\csname mt@last_tables\endcsname{\(0\)}
\expandafter\def\csname mt@no_examples_CEA_assigned\endcsname{\(-133\)}
\expandafter\def\csname mt@no_examples_CTA_assigned\endcsname{\(-7\)}
\expandafter\def\csname mt@no_examples_answers\endcsname{101}
\expandafter\def\csname mt@no_examples_gained\endcsname{3}
\expandafter\def\csname mt@no_examples_lost\endcsname{132}
\expandafter\def\csname mt@no_examples_tables\endcsname{\(-2\)}
\expandafter\def\csname mt@no_heading_caption_CEA_assigned\endcsname{\(-50\)}
\expandafter\def\csname mt@no_heading_caption_CTA_assigned\endcsname{\(-3\)}
\expandafter\def\csname mt@no_heading_caption_answers\endcsname{180}
\expandafter\def\csname mt@no_heading_caption_gained\endcsname{0}
\expandafter\def\csname mt@no_heading_caption_lost\endcsname{50}
\expandafter\def\csname mt@no_heading_caption_tables\endcsname{\(0\)}
\expandafter\def\csname mt@order_flips\endcsname{14}
\expandafter\def\csname mt@other_agree\endcsname{5}
\expandafter\def\csname mt@other_disagree\endcsname{57}
\expandafter\def\csname mt@other_share\endcsname{0.12\%}
\expandafter\def\csname mt@other_witnesses\endcsname{62}
\expandafter\def\csname mt@phase_flags\endcsname{73}
\expandafter\def\csname mt@phase_full\endcsname{49}
\expandafter\def\csname mt@phase_one\endcsname{16}
\expandafter\def\csname mt@prop_flags\endcsname{821}
\expandafter\def\csname mt@prop_full\endcsname{546}
\expandafter\def\csname mt@prop_full_votes\endcsname{115}
\expandafter\def\csname mt@prop_half\endcsname{782}
\expandafter\def\csname mt@proposal_tables\endcsname{987}
\expandafter\def\csname mt@role_flags\endcsname{894}
\expandafter\def\csname mt@role_pages\endcsname{374}
\expandafter\def\csname mt@role_tables\endcsname{845}
\expandafter\def\csname mt@rule_top_two\endcsname{128}
\expandafter\def\csname mt@sample_cases\endcsname{200}
\expandafter\def\csname mt@sample_pages\endcsname{200}
\expandafter\def\csname mt@strike_us\endcsname{42}
\expandafter\def\csname mt@topic_count\endcsname{3}
\expandafter\def\csname mt@veto_carr\endcsname{2}
\expandafter\def\csname mt@veto_collins\endcsname{1}
\expandafter\def\csname mt@veto_direct\endcsname{16}
\expandafter\def\csname mt@veto_novikov\endcsname{14}
\expandafter\def\csname mt@sem_D_row\endcsname{60 & 53 & 2 & 4 & 1}
\expandafter\def\csname mt@sem_P_row\endcsname{60 & 51 & 5 & 4 & 0}
\expandafter\def\csname mt@sem_R_row\endcsname{200 & 198 & 1 & 1 & 0}
\expandafter\def\csname mt@sem_T_row\endcsname{60 & 49 & 3 & 8 & 0}
\expandafter\def\csname mt@sem_compatible\endcsname{351}
\expandafter\def\csname mt@sem_disputed\endcsname{12}
\expandafter\def\csname mt@sem_donors\endcsname{200}
\expandafter\def\csname mt@sem_excluded\endcsname{1,082}
\expandafter\def\csname mt@sem_forms\endcsname{24}
\expandafter\def\csname mt@sem_identity\endcsname{86}
\expandafter\def\csname mt@sem_incompatible\endcsname{11}
\expandafter\def\csname mt@sem_incompatible_tables\endcsname{25}
\expandafter\def\csname mt@sem_n\endcsname{380}
\expandafter\def\csname mt@sem_pages\endcsname{375}
\expandafter\def\csname mt@sem_pairs\endcsname{2,329}
\expandafter\def\csname mt@sem_priority\endcsname{211}
\expandafter\def\csname mt@sem_priority_pages\endcsname{35}
\expandafter\def\csname mt@sem_role_agreement\endcsname{299}
\expandafter\def\csname mt@sem_role_ambiguous\endcsname{56}
\expandafter\def\csname mt@sem_role_defensible\endcsname{6}
\expandafter\def\csname mt@sem_role_incompatible\endcsname{46}
\expandafter\def\csname mt@sem_role_uninformative\endcsname{193}
\expandafter\def\csname mt@sem_roles\endcsname{301}
\expandafter\def\csname mt@sem_self_directions\endcsname{118}
\expandafter\def\csname mt@sem_self_pairs\endcsname{1,168}
\expandafter\def\csname mt@sem_temporal\endcsname{125}
\expandafter\def\csname mt@sem_transfer_agreement\endcsname{198}
\expandafter\def\csname mt@sem_uncertain\endcsname{17}
\expandafter\def\csname mt@sem_votes\endcsname{2,018}
\expandafter\def\csname mt@sem_wine\endcsname{55}
\expandafter\def\csname mt@sem_wine_rows\endcsname{69}
\expandafter\def\csname mt@sem_wine_support\endcsname{49}
\newcommand{\res}[1]{\ifcsname mt@#1\endcsname\csname mt@#1\endcsname\else
  \PackageError{MammoTab}{Unknown result #1}{}\fi}
\newcommand{\qid}[1]{\mammowikidataid{#1}}
\newcommand{\pid}[1]{\mammowikidataid[Property:]{#1}}
\providecommand{\doi}[1]{\href{https://doi.org/#1}{\nolinkurl{doi:#1}}}

\begin{document}
\maketitle

\begin{abstract}
We present MammoTab 2026 (v3.0 alpha), a dataset of \res{tables} English Wikipedia tables for semantic table interpretation.
Its annotations link \res{items} cells to Wikidata entities, assign classes to \res{typed} columns and specify Wikidata properties for \res{CPA} ordered pairs of columns.
The dataset contains \res{ratio_one} times as many tables as the 2022 edition and \res{ratio_two} times as many as the 2025 edition.
Earlier editions relied on Wikipedia links spanning entire cells to identify entities.
The 2026 edition also uses repeated mentions and column context to resolve unlinked or ambiguous names.
Each table record includes the cell text, retained links, entity resolution decisions and direct type information.
We used these records to examine whether agreement with Wikipedia and Wikidata is sufficient to establish semantic correctness.
In a retrospective experiment, we masked Wikipedia links on validation pages.
Using other occurrences of the same name, we predicted entities for \res{test_covered} of eligible repeated mentions.
Of these predictions, \res{test_agreement} matched the hidden entities and all coincided with direct title lookup.
In a separate AI-assisted review, we judged \res{sem_role_incompatible} of \res{sem_roles} previously flagged property assignments incompatible with the roles of the columns, even though Wikidata supported each property for a majority of eligible entity pairs.
MammoTab thus enables researchers to examine where annotations agree with the source data yet misrepresent the table's meaning.
Estimating accuracy across the dataset requires independent human assessment.
\end{abstract}

\section{Introduction}

A Wikidata statement can be true of two cells and still misrepresent the relation between their columns. In the 2008--09 Falkirk fixture table, the match against Hibernian on 16 August 2008 took place at Easter Road. The same opponent appears on 29 November at Falkirk Stadium. Wikidata lists Easter Road as Hibernian's home ground.\footnote{%
Falkirk match table, Scottish Premier League section.\newline
\url{https://en.wikipedia.org/w/index.php?oldid=1369372870\#Scottish_Premier_League}\newline
Wikidata statement on Hibernian's home venue.\newline
\url{https://www.wikidata.org/wiki/Q192597\#P115}} The match venue coincides with the opponent's home ground in August but differs in November. MammoTab assigns no property between these columns in \texttt{enwiki-18301347-2}.

The Semantic Web Challenge on Tabular Data to Knowledge Graph Matching (SemTab) includes three core tasks for semantic table interpretation \citep{JimenezRuiz2020SemTab,Hassanzadeh2025SemTab}.\footnote{%
Official SemTab challenge website.\newline
\url{https://www.cs.ox.ac.uk/isg/challenges/sem-tab/}} Cell entity annotation (CEA) identifies the entity mentioned in a cell. Column type annotation (CTA) assigns a class to a column. Column property annotation (CPA) identifies a relation from a subject column to an object column.

Context matters for individual cells too. In a table of ABA clubs in European competitions, a cell displaying \emph{Top 16} links to the section on that round in the article about the 2007--08 ULEB Cup.\footnote{%
Wikipedia table of ABA clubs in European competitions.\newline
\url{https://en.wikipedia.org/w/index.php?oldid=1317235283\#ABA_clubs_in_European_competitions}\newline
Linked Top 16 section of the 2007--08 ULEB Cup article.\newline
\url{https://en.wikipedia.org/w/index.php?oldid=1374881900\#Top_16}} Here the cell denotes a stage of the competition. In the three rows showing \emph{Top 16} in \texttt{enwiki-25347825-7}, MammoTab assigns the cup's Wikidata item (\qid{Q1576148}) to \emph{ULEB Cup} in the Competition column and leaves the Progress cells unresolved. The distinction matters because column annotations use cell assignments as evidence.

MammoTab~2022 (v1) introduced a corpus of Wikipedia tables with Wikidata annotations for CEA and CTA, covering naturally occurring aliases, homonyms and missing Wikipedia targets \citep{Marzocchi2022MammoTab}. MammoTab~2025 (v2) added directed CPA, metadata for challenges such as missing context, variation in table size and lexical variation, and prompt templates for training and evaluating large language models. It used LamAPI for its lookups \citep{Cremaschi2026MammoTab25,Cremaschi2025MammoTab25Dataset,Avogadro2023LamAPI}. The 2026 alpha keeps the three tasks and resolves mentions offline against fixed Wikipedia and Wikidata snapshots. The reference build applies deterministic rules and fixed corrections. The generator runs without a language model. Separate AI-assisted reviews informed the corrections and probed the resulting labels. The alpha designation reflects ongoing refinement of the annotation rules and evaluation of the resulting reference labels.

\mammotabalpha{} keeps the cell text, retained links, resolution decisions and direct type evidence alongside the task labels. We use these records to ask three questions. First, what can agreement with an existing link tell us about transferring an item to another occurrence of the same name? We hide linked mentions and separately look for corroboration of actual transfers in other tables on the same page. Throughout, a cell \emph{without a retained link} may have had no link in the source or may have lost one during extraction.

Second, how much does column evidence contribute when a name still has several candidate items? We vary the examples and headings available to the disambiguation rule and trace the effects on cell labels, column classes and table inclusion. We also reconstruct the effect of applying vetoes recorded in an earlier language model experiment. Third, which classes and properties remain available for evaluation when we require more rows to supply direct types or eligible entity pairs? We compare the resulting loss of vocabulary with the loss expected from sampling assignments or whole pages.

We trace one Miami sports table through the three tasks (Section~\ref{sec:example}), compare editions and related resources (Sections~\ref{sec:comparison} and~\ref{sec:related}), and describe generation, data formats and evaluation (Sections~\ref{sec:generation}--\ref{sec:design}). The results include a post hoc comparison with the meanings of cells and column headings (Section~\ref{sec:semantic-results}). They motivate a protocol for independent human assessment in Section~\ref{sec:manual-evaluation}. The \href{https://github.com/unimib-datAI/mammotab/tree/69fc18e0cd0efd056761150beef7dff714b66e31/paper/anc}{supplement} lets readers reproduce the aggregate analyses without a Wikidata index.

\section{What an annotation record contains}
\label{sec:example}

MammoTab uses the same table identifier in the CEA, CTA and CPA task files. Its per-table JSON record aligns cell text and retained links with resolution statuses, Wikidata items and stored direct types. It also records the selected classes. The CPA annotation file lists directed properties by table identifier and ordered column pair. Figure~\ref{fig:miami} shows four of the six columns of a five-row sports table from the English Wikipedia article on Miami.\footnote{%
Wikipedia contributors, \emph{Miami}, Sports section, revision 1381884688.\newline
\url{https://en.wikipedia.org/w/index.php?oldid=1381884688\#Sports}\newline
The figure redraws selected entries and adds annotations. The source text is available under CC BY-SA 4.0.\newline
\url{https://creativecommons.org/licenses/by-sa/4.0/}}

\begin{figure}[!ht]
\centering
\newcommand{\miamiannotatedcell}[5][mammoCea]{%
  \node[miami text] at (#2,#3) {#4};%
  \node[miami item,fill=#1!11!white,text=#1,yshift=-10pt] at (#2,#3)
    {\href{https://www.wikidata.org/wiki/#5}{\texttt{#5}}};%
}
\newcommand{\miamirelation}[5]{%
  \draw[miami arrow] (#1,0) -- (#1,#3)
    -- node[miami property] {\texttt{#4}\enspace#5} (#2,#3) -- (#2,0);%
  \fill[mammoCpa] (#1,0) circle[radius=1.35pt];%
}
\begin{tikzpicture}[
    x=1pt, y=-1pt,
    miami text/.style={anchor=west, inner sep=0pt, text=mammoInk, font=\small\sffamily},
    miami header/.style={
      miami text, align=left, font=\small\sffamily\bfseries
    },
    miami item/.style={
      miami text, rounded corners=2pt, inner xsep=2pt,
      inner ysep=0.8pt, font=\footnotesize
    },
    miami tag/.style={miami text, font=\footnotesize\sffamily\bfseries},
    miami detail/.style={miami text, text=mammoText, font=\footnotesize\sffamily},
    miami arrow/.style={
      -{Stealth[length=4.5pt,width=4pt]}, rounded corners=3pt,
      draw=mammoCpa, line width=0.9pt
    },
    miami property/.style={
      above=1.5pt, inner sep=0pt, text=mammoCpa, font=\footnotesize\sffamily
    },
    miami rule/.style={draw=mammoLine, line width=0.45pt},
    miami grid/.style={miami rule, draw=mammoLine!60!white}
  ]
  \fill[mammoCpa!5!white] (0,-57) rectangle (464,0);
  \fill[mammoCpa!11!white] (0,-57) rectangle (42,0);
  \fill[mammoTint] (0,0) rectangle (464,25);
  \fill[mammoCea!11!white] (0,25) rectangle (42,140);
  \foreach \y in {25,71,117} {
    \fill[mammoCea!3!white] (42,\y) rectangle (464,{\y+23});
  }
  \fill[mammoCta!5!white] (0,140) rectangle (464,168);
  \fill[mammoCta!11!white] (0,140) rectangle (42,168);
  \draw[miami rule] (0,-57) rectangle (464,168);
  \foreach \y in {0,25,140} {\draw[miami rule] (0,\y) -- (464,\y);}
  \foreach \y in {48,71,94,117} {\draw[miami grid] (42,\y) -- (464,\y);}
  \foreach \x in {158,268,355} {\draw[miami grid] (\x,0) -- (\x,168);}
  \draw[miami rule] (42,-57) -- (42,168);

  \node[miami tag,text=mammoCpa] at (8,-28.5) {CPA};
  \miamirelation{443}{62}{-42}{P466}{occupant}
  \miamirelation{79}{421}{-27}{P115}{home venue}
  \miamirelation{106}{197}{-12}{P641}{sport}
  \miamirelation{396}{230}{-12}{P641}{sport}

  \node[miami header] at (50,12.5) {Club (0)};
  \node[miami header] at (166,12.5) {Sport (1)};
  \node[miami header,font=\footnotesize\sffamily\bfseries] at (276,12.5) {Miami Area since\\[-1pt](2)};
  \node[miami header] at (363,12.5) {Venue (4)};

  \node[miami tag,text=mammoCea] at (8,32) {CEA};
  \foreach \row/\club/\clubid/\sport/\sportid/\sportyear/\venue/\venueid in {
    0/Miami Dolphins/Q223243/American football/Q41323/1965/Hard Rock Stadium/Q864339,
    1/Florida Panthers/Q204623/Ice hockey/Q41466/1993/Amerant Bank Arena/Q795526,
    2/Miami Heat/Q169138/Basketball/Q5372/1988/Kaseya Center/Q420129,
    3/Miami Marlins/Q652879/Baseball/Q5369/1993/LoanDepot Park/Q1368138,
    4/Inter Miami CF/Q16844931/Soccer/Q2736/2018/Nu Stadium/Q17018920%
  } {
    \pgfmathsetmacro{\rowy}{32+23*\row}
    \miamiannotatedcell{50}{\rowy}{\club}{\clubid}
    \miamiannotatedcell{166}{\rowy}{\sport}{\sportid}
    \node[miami text] at (276,\rowy) {\sportyear};
    \miamiannotatedcell{363}{\rowy}{\venue}{\venueid}
  }
  \node[miami detail] at (201,134) {redirect};

  \node[miami tag,text=mammoCta] at (8,149) {CTA};
  \miamiannotatedcell[mammoCta]{50}{149}{Sports team}{Q12973014}
  \miamiannotatedcell[mammoCta]{166}{149}{Sport}{Q349}
  \node[miami text,text=mammoCta] at (276,149) {\unknown};
  \miamiannotatedcell[mammoCta]{363}{149}{Stadium}{Q483110}
\end{tikzpicture}
\caption{Four columns of \texttt{enwiki-53846-7}. Numbers in parentheses give zero-based column positions in the full exported table. Wikidata item identifiers appear below cell text and class identifiers below class names. Each CPA arrow starts at a dot on the subject column and points to the object column.}
\label{fig:miami}
\end{figure}

\begin{samepage}
\paragraph{Cells.}
In the last row, \emph{Soccer} links through a redirect to the article on association football. The record assigns \qid{Q2736} and stores \texttt{redirect} as the resolution status. The figure omits the League and League Championships columns. One of the five championship cells has a link-based item assignment, which makes the whole column a CEA target. The other four cells receive \unknown{} because each contains multiple source links and none survives link selection. The five year cells fall outside the CEA target set. In all, the table has 25 CEA targets with 21 item assignments and four \unknown{} labels. The \nil{} label marks eligible links to missing article titles.

\end{samepage}

\paragraph{Classes.}
CTA assigns a class to four of the six columns. Of the three assigned classes shown, \emph{stadium} (\qid{Q483110}) appears directly in four Venue rows, \emph{sport} (\qid{Q349}) in one Sport row, and \emph{sports team} (\qid{Q12973014}) in no Club row. The stored direct types show where a selected class appears explicitly. Reconstructing votes inherited from subclasses also requires the Wikidata class hierarchy used by the generator. The year column is a CTA target and receives \unknown{}.

\paragraph{Relations.}
Figure~\ref{fig:miami} shows four of the six directed properties. Club and Venue have five distinct eligible item pairs in each direction. In the indexed snapshot, four pairs support \emph{home venue} (\pid{P115}) from Club to Venue. All five support \emph{occupant} (\pid{P466}) in reverse. The difference comes from Inter Miami CF and Nu Stadium. The index records the club as an occupant of the stadium but has no corresponding home-venue statement for the club. The archived items establish eligibility. Counting votes requires the graph.

\section{Differences from earlier MammoTab releases}
\label{sec:comparison}

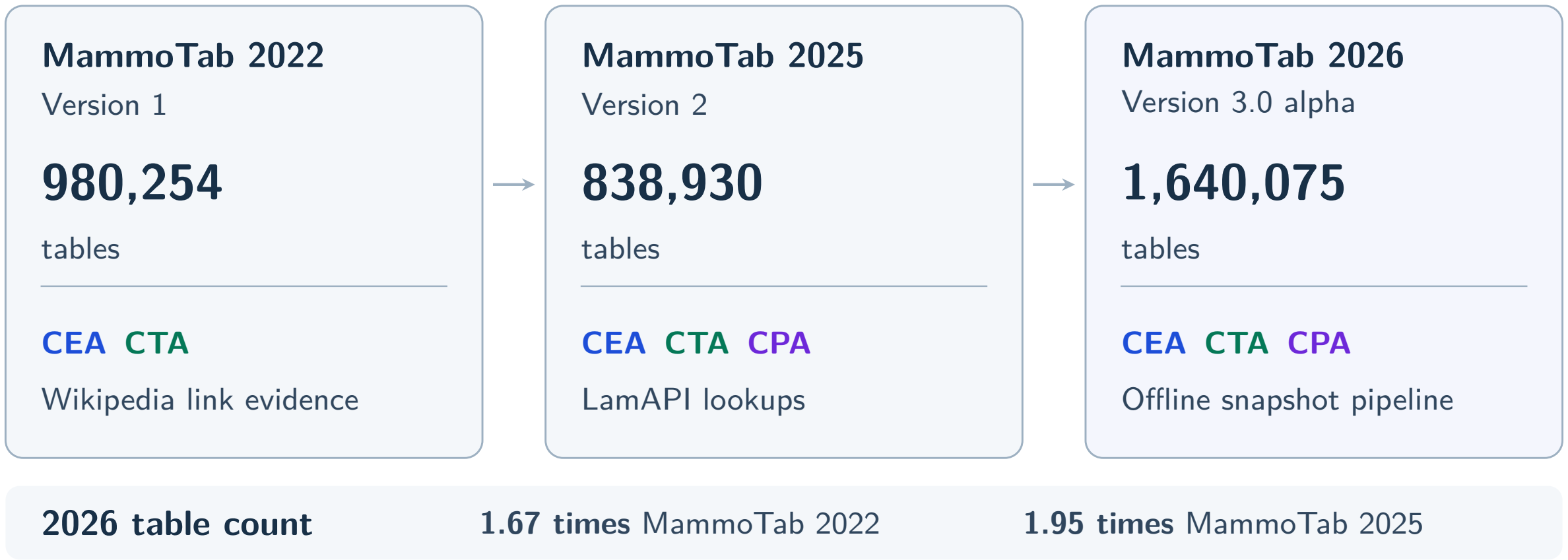
\begin{figure}[!htbp]
\centering
\newcommand{\editioncard}[7]{%
  \begin{scope}[xshift=#1pt]
    \path[edition frame,fill=#2] (0,0) rectangle (136,129);
    \node[edition name] at (10,115) {#3};
    \node[edition body] at (10,101) {#4};
    \node[edition count] at (10,78) {#5};
    \node[edition body] at (10,60) {tables};
    \draw[mammoLine,line width=0.45pt] (10,49) -- (126,49);
    \node[edition task] at (10,33) {#6};
    \node[edition body] at (10,16) {#7};
  \end{scope}%
}
\begin{tikzpicture}[
    x=1pt, y=1pt,
    edition frame/.style={draw=mammoLine, rounded corners=5pt, line width=0.55pt},
    edition body/.style={anchor=west, inner sep=0pt, text=mammoText, font=\footnotesize\sffamily},
    edition name/.style={edition body, text=mammoInk, font=\small\sffamily\bfseries},
    edition count/.style={edition body, text=mammoInk, font=\Large\sffamily\bfseries},
    edition task/.style={edition body, font=\footnotesize\sffamily\bfseries},
    edition arrow/.style={-{Stealth[length=3.7pt,width=3.5pt]}, draw=mammoLine, line width=0.8pt}
  ]
  \editioncard{0}{mammoTint}{MammoTab 2022}{Version 1}{980,254}
    {\textcolor{mammoCea}{CEA}\enspace\textcolor{mammoCta}{CTA}}{Wikipedia link evidence}
  \editioncard{154}{mammoTint}{MammoTab 2025}{Version 2}{838,930}
    {\textcolor{mammoCea}{CEA}\enspace\textcolor{mammoCta}{CTA}\enspace\textcolor{mammoCpa}{CPA}}{LamAPI lookups}
  \editioncard{308}{mammoCea!5!white}{MammoTab 2026}{Version 3.0 alpha}{\res{tables}}
    {\textcolor{mammoCea}{CEA}\enspace\textcolor{mammoCta}{CTA}\enspace\textcolor{mammoCpa}{CPA}}{Offline snapshot pipeline}
  \draw[edition arrow] (139,78) -- (151,78);
  \draw[edition arrow] (293,78) -- (305,78);

  \path[fill=mammoTint,rounded corners=4pt] (0,-29) rectangle (444,-8);
  \node[edition name] at (10,-18.5) {2026 table count};
  \node[edition body] at (135,-18.5) {\textbf{\res{ratio_one} times} MammoTab 2022};
  \node[edition body] at (290,-18.5) {\textbf{\res{ratio_two} times} MammoTab 2025};
\end{tikzpicture}
\caption{Annotation methods, task coverage and table counts for the MammoTab releases compared here. Each ratio compares the 2026 release with the corresponding earlier release.}
\label{fig:editions}
\end{figure}

Figure~\ref{fig:editions} and Table~\ref{tab:history} compare the three editions. A preliminary version of MammoTab~25 was used for CEA at SemTab~2024 \citep[Sec.~1]{Cremaschi2026MammoTab25}. The MammoTab~25 paper describes its link-derived CEA labels as a \emph{gold standard} and its inferred class and property labels as \emph{silver standards} \citep[Sec.~4]{Cremaschi2026MammoTab25}.

\begin{table}[!ht]
\caption{Annotation and evaluation across the MammoTab editions. Table counts refer to the full 2022 and 2025 releases and to the 2026 release analyzed in this study \citep{Marzocchi2022MammoTab,Cremaschi2026MammoTab25,Cremaschi2025MammoTab25Dataset}.}
\label{tab:history}
\mammotablayout
\setlength{\tabcolsep}{6pt}
\begin{tabularx}{\linewidth}{L{0.13\linewidth}YYY}
\toprule
\rowcolor{mammoTint}
\tableheading{Aspect} & \tableheading{MammoTab 2022}\newline (v1) &
  \tableheading{MammoTab 2025}\newline (v2) & \tableheading{MammoTab 2026}\newline (v3.0 alpha)\\
\midrule
\tableheading{Tables} & 980,254 & 838,930 & \res{tables}\\
\addlinespace
\rowcolor{mammoCea!5!white}
\tableheading[mammoCea]{CEA} & Wikidata items from full-cell Wikipedia links & Full-cell links resolved via LamAPI \citep[Sec.~4.2]{Cremaschi2026MammoTab25} & Sitelinks, repeated mentions and column evidence\\
\rowcolor{mammoCta!5!white}
\tableheading[mammoCta]{CTA} & Most specific shared class, with full coverage below five rows and at least 60\% otherwise & Same class selection and coverage rule & Row-count-dependent coverage, distinct-item checks and role-specific evidence\\
\rowcolor{mammoCpa!5!white}
\tableheading[mammoCpa]{CPA} & Outside the task scope & Most frequent predicate retrieved via LamAPI & Majority voting over distinct ordered pairs with role checks\\
\addlinespace
\tableheading{Metadata} & Page-level JSON with tables, links and type evidence & Page-level JSON with challenge tags, plus four prompt templates for language models & Per-table evidence, resolution statuses and a snapshot manifest\\
\addlinespace
\tableheading{Evaluation} & MTab for CEA and CTA on 5,000 tables without \nil{} mentions & Challenge-focused CEA evaluation with language models on 870 tables & Archive-wide consistency checks and retrospective analyses of annotation evidence\\
\bottomrule
\end{tabularx}
\end{table}

The earlier editions used Wikipedia red links to identify \nil{} cases and flagged cells with complex links as uncertain \citep{Marzocchi2022MammoTab,Cremaschi2026MammoTab25}. The alpha checks the target title against its complete Wikipedia snapshot and uses \unknown{} for targets without a supported assignment.

For MammoTab~2022, the paper dates the Wikidata snapshot to 20 May 2022 \citep[Sec.~3]{Marzocchi2022MammoTab}, while the v1.0 dataset record gives 8 July 2022 \citep{Marzocchi2022MammoTab22Dataset}. The snapshot dates for MammoTab~2025 and the 2026 alpha are 20 July 2024 \citep[Sec.~4]{Cremaschi2026MammoTab25} and 23 November 2026, respectively.

The editions use different snapshots, table-selection rules and evaluation designs. A controlled comparison would apply each annotation policy to the same input tables and graph snapshot. On pages excluded from rule development, independent reviewers could adjudicate additions, withdrawals and changes without seeing which policy produced each label.

\section{Related resources}
\label{sec:related}

Table~\ref{tab:resources} compares annotation units and evidence. Limaye's Wiki\_Link uses Wikipedia hyperlinks. WikiGS matches rows to entities using a designated label column \citep{Limaye2010WebTables,Efthymiou2017WikiGS}. Limaye200 and Tough Tables provide human judgments on column semantics and difficult entity links, respectively \citep{Zhang2017TableMiner,Cutrona2020ToughTables}. The generated SemTab 2020 rounds and the 2022 HardTables splits derive tables and targets from Wikidata \citep{JimenezRuiz2020SemTabResults,Abdelmageed2023SemTab22}.

The closest precedent for our masking experiment is \citet[Sections 5.2 and 5.3]{Bhagavatula2015TabEL}. Their TabEL study evaluated entity linking both after removing all existing links and with other links still available for context. We focus on repeated text within a column. We hide an entire contiguous run, compare the resulting prediction with lookup of the visible text alone, and trace agreement to the title used for the hidden reference. We also examine cells that actually received a transferred item. The different populations and reference construction preclude a direct comparison of scores.

\begin{table}[!ht]
\caption{Sources of annotation evidence in selected resources. The unit of observation determines which comparisons can be made across tasks.}
\label{tab:resources}
\mammotablayout
\begin{tabularx}{\linewidth}{L{0.25\linewidth}YY}
\toprule
\rowcolor{mammoTint}
\tableheading{Resource} & \tableheading{Evidence} & \tableheading{Unit of observation}\\
\midrule
WikiGS \citep{Efthymiou2017WikiGS} & Links in a Wikipedia label column & Row matched to an entity\\
Tough Tables \citep{Cutrona2020ToughTables} & Curated entity links and automatically derived types & Entity mention or column type\\
TURL \citep{Deng2021TURL} & Wikipedia hyperlinks and Freebase evidence for classes and relations & Mentions, columns or column pairs in task-specific datasets\\
GitTables \citep{Hulsebos2023GitTables} & Column names matched to DBpedia and Schema.org terms & Column mapped to an ontology term\\
SOTAB \citep{Korini2022SOTAB} & Structured Web markup and Schema.org vocabulary & Column or subject-to-object column pair\\
Wikary \citep{Mazurek2023Wikary} & Wikipedia rows matched to qualified Wikidata statements & Row matched to a statement with qualifiers\\
\rowcolor{mammoTint}
\tableheading{MammoTab 2026} & Wikipedia links, graph statements and resolution status &
  \textcolor{mammoCea}{Cells}, \textcolor{mammoCta}{columns} and \textcolor{mammoCpa}{ordered column pairs} with shared table IDs\\
\bottomrule
\end{tabularx}
\end{table}

Table~\ref{tab:related} distinguishes collections, curated benchmarks and task splits. GitTables reports 1,021,143 tables in its collection and 1,101 in its curated CTA benchmark \citep[Secs.~4.1 and~5.3]{Hulsebos2023GitTables}. WikiGS reports row-level matches from 485,096 tables \citep[Table~1]{Efthymiou2017WikiGS}. TURL uses separate splits for pretraining, entity linking, column typing and relation extraction \citep[Secs.~5.1 and~6.2--6.4]{Deng2021TURL}.

\newgeometry{margin=0.42in}
\begin{landscape}
\noindent\begin{minipage}{\linewidth}
\centering
\captionsetup{font=footnotesize,skip=3pt}
\captionof{table}{Corpus sizes and annotation counts. The units include target positions, assignments and vocabulary sizes. SemTab 2019 counts and SemTab 2020 means follow the reports. For SemTab 2020, HardTables and WikidataTables, we count released tables and distinct target coordinates. The reports list 34,295 tables in 2020 R1 and 4,679 test tables in HardTables 2022 R2. SOTAB includes the large training, validation and full test sets. MammoTab reports assignments and \nil{} cells. DBP, WD and SCH denote DBpedia, Wikidata and Schema.org. A dash marks an unavailable or inapplicable count.}
\label{tab:related}
\ifPDFTeX\fontsize{8.5}{9.2}\else\fontsize{8}{9}\fi\selectfont
\setlength{\tabcolsep}{2.2pt}
\renewcommand{\arraystretch}{0.95}
\newcommand{\relna}{\textcolor{mammoText}{\textemdash}}
\newcommand{\relgroup}[1]{%
  \rowcolor{mammoTint}\multicolumn{8}{@{}l@{}}{\tableheading{\strut #1}}\\%
}
\rowcolors{2}{mammoTint!48!white}{white}
\begin{tabularx}{\linewidth}{@{}L{0.176\linewidth}
  >{\raggedleft\arraybackslash}p{0.114\linewidth}
  L{0.121\linewidth} >{\raggedleft\arraybackslash}p{0.056\linewidth}
  L{0.134\linewidth} L{0.113\linewidth} L{0.079\linewidth} Y@{}}
\toprule
\rowcolor{mammoTint}
\tableheading{Dataset / split} & \tableheading{Tables} & \tableheading[mammoCea]{Cell / row labels} & \tableheading[mammoCea]{NIL cells} &
\tableheading[mammoCta]{Table / column labels} & \tableheading[mammoCpa]{Property / relation annotations} &
\tableheading{Label source} & \tableheading{Dimensions or scope} \\
\midrule
\relgroup{Early Web and Wikipedia benchmarks}
Limaye Wiki\_Link \citep{Limaye2010WebTables} & 6,085 & 131,807 linked cells & \relna & \relna & \relna & Wikipedia & Mean 20 rows \\
Limaye Wiki\_Manual \citep{Limaye2010WebTables} & 36 & 1,691 & \relna & 73 & 10 & Wiki / YAGO & Manual annotations \\
Limaye Web\_Manual \citep{Limaye2010WebTables} & 371 & 9,239 & \relna & 674 & 44 & Wiki / YAGO & Manual annotations \\
Limaye Web\_Relations \citep{Limaye2010WebTables} & 30 & \relna & \relna & \relna & 36 & YAGO & Manual relations \\
LimayeAll \citep{Zhang2017TableMiner} & 6,310 & 227,046 linked cells & \relna & \relna & \relna & Freebase & Rebuilt from refreshed pages \\
Limaye200 \citep{Zhang2017TableMiner} & 200 & \relna & \relna & 615 cols. & 361 rels. & Freebase & Human-assessed subset \\
MusicBrainz \citep{Zhang2017TableMiner} & 1,406 & 93,266 entity labels & \relna & 9,842 cols. & 7,030 rels. & Freebase & IDs and manual schema \\
IMDb \citep{Zhang2017TableMiner} & 7,416 & 92,321 entity labels & \relna & 7,416 cast cols. & \relna & Freebase & IDs and manual types \\
T2Dv2 (2017 report) \citep{Ritze2017T2Dv2} & 779 & 25,119 row matches & \relna & 237 table-class matches & 618 col.-property & DBP 2014 & 237 tables with instance matches \\
Web table stitching \citep{Lehmberg2017Stitching} & 1,000 & \relna & \relna & \relna & 427 col.-property & DBP & 401 hosts, median 4 rows \\
WikiGS \citep{Efthymiou2017WikiGS} & 485,096 & 4,453,329 linked rows & \relna & \relna & \relna & DBP Oct.~2015 & 7,437,606 rows, hyperlinks \\
\midrule
\relgroup{SemTab rounds and challenge sets}
2019 R1 \citep{JimenezRuiz2020SemTab} & 64 & 8,418 & \relna & 120 & 116 & DBP & Mean 142 rows, 5 cols. \\
2019 R2 \citep{JimenezRuiz2020SemTab} & 11,924 & 463,796 & \relna & 14,780 & 6,762 & DBP & Mean 25 rows, 5 cols. \\
2019 R3 \citep{JimenezRuiz2020SemTab} & 2,161 & 406,827 & \relna & 5,752 & 7,575 & DBP & Mean 71 rows, 5 cols. \\
2019 R4 \citep{JimenezRuiz2020SemTab} & 817 & 107,352 & \relna & 1,732 & 2,747 & DBP & Mean 63 rows, 4 cols. \\
2020 generated R1 \citep{JimenezRuiz2020SemTabResults} & 34,294 & 985,110 & \relna & 34,294 & 135,774 & WD Apr.~2020 & Mean 7.3 rows, \href{https://doi.org/10.5281/zenodo.4282879}{2020 release} \\
2020 generated R2 \citep{JimenezRuiz2020SemTabResults} & 12,173 & 283,447 & \relna & 26,727 & 43,753 & WD Apr.~2020 & Mean 6.9 rows \\
2020 generated R3 \citep{JimenezRuiz2020SemTabResults} & 62,614 & 768,325 & \relna & 97,586 & 166,633 & WD Apr.~2020 & Mean 6.3 rows \\
2020 generated R4 \citep{JimenezRuiz2020SemTabResults} & 22,207 & 994,921 & \relna & 31,922 & 56,476 & WD Apr.~2020 & Mean 21 rows \\
Tough Tables original \citep{Cutrona2020ToughTables} & 180 & 663,830 matches & \relna & 538 matched cols. & \relna & DBP 2016-10 & 194,468 rows, 804 cols., 3,292 unmatched mentions \\
HardTables 2022 R1 \citep{Abdelmageed2023SemTab22} & 200 / 3,691 & 1,406 / 26,189 & \relna & 240 / 4,511 & 319 / 5,745 & WD & Validation / test \\
\href{https://doi.org/10.5281/zenodo.7416036}{HardTables 2022 R2} \citep{Abdelmageed2023SemTab22} & 457 / 4,649 & 1,829 / 20,411 & \relna & 374 / 4,278 & 343 / 3,919 & WD & Val. / test, test mean 5.57 rows \\
WikidataTables 2023 R1 \citep{Hassanzadeh2023SemTab} & 500 / 9,917 & 4,247 / 64,542 & \relna & 623 / 12,331 & 710 / 14,413 & WD & Val. / test, \href{https://github.com/sem-tab-challenge/2023/blob/main/datasets/WikidataTables2023R1.tar.gz}{2023 release} \\
\midrule
\relgroup{Task-specific and large-scale releases}
TURL corpus \citep{Deng2021TURL} & 570,171/5,036/4,964 & \relna & \relna & \relna & \relna & Wikipedia & Pretrain / val. / test \\
TURL entity linking \citep{Deng2021TURL} & 192,728 / 4,964 & 1,264,217 / 297,018 & \relna & \relna & \relna & Wikipedia & Train / test, mentions \\
TURL column typing \citep{Deng2021TURL} & 397,098/4,844/4,764 & \relna & \relna & 628,254/13,391/13,025 & \relna & Freebase & 255 types, train/dev/test cols. \\
TURL relation extraction \citep{Deng2021TURL} & 52,943/1,560/1,467 & \relna & \relna & \relna & 62,954/2,175/2,072 & Freebase & 121 rels., train/dev/test pairs \\
SOTAB v1 CTA \citep{Korini2022SOTAB} & 59,548 & \relna & \relna & 162,351 cols., 91 labels & \relna & SCH & 46,790 / 5,732 / 7,026 tables \\
SOTAB v1 CPA \citep{Korini2022SOTAB} & 48,379 & \relna & \relna & \relna & 174,998 pairs, 176 props. & SCH & 37,128 / 4,771 / 6,480 tables \\
GitTables 1M \citep{Hulsebos2023GitTables} & 1,021,143 & \relna & \relna & 8.5M DBP, 8.4M SCH cols. & \relna & DBP / SCH & 962K tables with SCH semantic labels, mean 142 rows, 12 cols. \\
GitTables curated CTA \citep{Hulsebos2023GitTables} & 1,101 & \relna & \relna & 122 DBP, 59 SCH types & \relna & DBP / SCH & Distinct types from headers \\
\href{https://doi.org/10.5281/zenodo.8124160}{GitTables SemTab 2022 R3} \citep{Abdelmageed2023SemTab22} & 6,892 & \relna & \relna & 6,228 DBP prop., 4,411 SCH prop., 1,000 SCH class & \relna & DBP / SCH & CTA test targets, column split \\
REDTab-standard \citep{Singh2022REDTab} & 9,149 & \relna & \relna & \relna & 22,236 annotations, 23 relation types & Task labels & 4,682 train / 17,554 test records \\
BiodivTab 2022 \citep{Abdelmageed2022BiodivTabDataset} & 50 & 31,468 WD, 33,405 DBP targets & 20 WD, 5,143 DBP & 614 WD, 569 DBP targets & \relna & WD / DBP & 13 originals, 37 variants \\
Wikary \citep{Mazurek2023Wikary} & 31,993 & \relna & \relna & \relna & \relna & WD & 750 row matches reviewed, Simple EN / NL / PL \\
TSOTSACorpus \citep{Jiomekong2023TSOTSA} & >16,000 & \relna & \relna & \relna & \relna & Biomed. ontol. & >60,000 foods, 200 groups, 800 components, curation ongoing \\
\midrule
\rowcolor{mammoTint}
\textbf{MammoTab 2026 v3.0 alpha} & \textbf{\res{tables}} & \res{items} assignments & \res{nil} & \res{typed} assignments & \res{CPA} assignments & WD Nov.~2026 & English Wikipedia with deterministic rules \\
\bottomrule
\end{tabularx}
\end{minipage}
\end{landscape}
\restoregeometry

These resources count different units, so their totals cannot be used to rank annotation coverage. For SemTab 2020 Round~4 we restrict all tasks to the generated table identifiers in the CEA reference file. This keeps the separate Tough Tables set out of the round totals.

Round~1 of the SemTab 2025 MammoTab track used about 870 tables with 84,907 annotated cells for CEA. It used \nil{} for mentions without a matching Wikidata entity \citep[Sec.~2.1]{Hassanzadeh2025SemTab}. In the 2026 release, \res{nil} cells carry \nil{} because their eligible Wikipedia link targets are absent from the source snapshot. For BiodivTab, Table~\ref{tab:related} counts target cells whose sole ground-truth label is \nil{}, separately for Wikidata and DBpedia \citep{Abdelmageed2022BiodivTabDataset}. The published figure of 33,405 cells per graph refers to the full ground-truth files \citep[Table~7]{Abdelmageed2023BiodivTab}.

SOTAB draws properties from Web markup \citep{Korini2022SOTAB}, REDTab relies on human annotation of column pairs \citep{Singh2022REDTab}, and Wikary aligns rows with qualified statements \citep{Mazurek2023Wikary}. TURL assigns a Freebase relation between subject and object columns when more than half of the entity pairs share it \citep[Sec.~6.4]{Deng2021TURL}. MammoTab counts distinct Wikidata pairs and evaluates both directions.

\section{Offline generation and archive refinement}
\label{sec:generation}

MammoTab~25 used LamAPI to map Wikipedia pages to Wikidata and retrieve predicates for entity pairs \citep{Avogadro2023LamAPI,Cremaschi2026MammoTab25}. The alpha generator performs those lookups against local snapshots. A Wikipedia \emph{wikilink} points to a page from the source markup. A Wikidata \emph{sitelink} associates an item with a page in a specific Wikipedia edition. The generator uses these links to resolve cell mentions.

\begin{figure}[!ht]
\centering
\begin{tikzpicture}[
    x=1pt, y=1pt,
    pipeline step/.style={
      draw=mammoLine, fill=mammoTint, rounded corners=3pt, align=left,
      font=\footnotesize\sffamily, text=mammoInk, inner xsep=7pt, inner ysep=6pt
    },
    pipeline input/.style={pipeline step, text width=177pt, align=center, font=\small\sffamily\bfseries},
    pipeline prep/.style={pipeline step, text width=177pt, minimum height=49pt},
    pipeline task/.style={pipeline step, text width=118pt, minimum height=55pt},
    pipeline release/.style={pipeline step, text width=305pt},
    pipeline flow/.style={draw=mammoText, line width=0.75pt, -{Stealth[length=4pt,width=3.5pt]}}
  ]
  \node[pipeline input] (wiki) at (109,0) {English Wikipedia XML shards};
  \node[pipeline input] (wikidata) at (337,0) {Wikidata JSON snapshot};
  \node[pipeline prep] (parse) at (109,-49) {\textbf{Catalog, extract and filter}\\
    Catalog titles and redirects. Parse tables and check link coverage at extraction and after filtering.};
  \node[pipeline prep] (index) at (337,-49) {\textbf{Build the local SQLite index}\\
    Store classes, directed item statements, sitelinks, labels and aliases.};
  \node[pipeline release,draw=mammoCea!51!white,fill=mammoCea!7!white] (cea) at (223,-109) {
    \textbf{\textcolor{mammoCea}{Initial cell resolution (CEA)}}\\
    Resolve mentions using links and table evidence. Keep a table if at least three cells in one body column have an item or \nil{} label.};
  \node[pipeline task,draw=mammoCta!51!white,fill=mammoCta!7!white] (cta) at (74,-183) {
    \textbf{\textcolor{mammoCta}{Column classes (CTA)}}\\
    Use the class hierarchy, row coverage and column roles.};
  \node[pipeline task,draw=mammoCea!51!white,fill=mammoCea!7!white] (extra) at (223,-183) {
    \textbf{\textcolor{mammoCea}{Additional cell items}}\\
    Apply targeted rules using the row's evidence.};
  \node[pipeline task,draw=mammoCpa!51!white,fill=mammoCpa!7!white] (cpa) at (372,-183) {
    \textbf{\textcolor{mammoCpa}{Directed properties (CPA)}}\\
    Vote over distinct eligible item pairs in each direction.};
  \node[pipeline release] (base) at (223,-252) {\textbf{Initial checkpoint in SemTab format}\\
    Write a target CSV and an annotation CSV for each task, plus tables, JSON evidence, a manifest and statistics.};

  \draw[pipeline flow] (wiki.south) -- (parse.north);
  \draw[pipeline flow] (wikidata.south) -- (index.north);
  \draw[pipeline flow] (parse.south) -- (parse.south |- cea.north);
  \draw[pipeline flow] (index.south) -- (index.south |- cea.north);
  \draw[pipeline flow] (cea.south) -- (223,-145) -| (cta.north);
  \draw[pipeline flow] (cta.east) -- (extra.west);
  \draw[pipeline flow] (extra.east) -- (cpa.west);
  \draw[pipeline flow] (cpa.south) -- (372,-222) -| (base.north);
\end{tikzpicture}
\caption{Offline generation from local dumps. Extraction and filtering each require at least three retained links in one body column. Initial cell resolution repeats the test with item and \nil{} labels. Initial CTA selection precedes the final row-based inferences for origins, films and venues. During export, CPA excludes items inferred from another cell in the same row.}
\label{fig:pipeline}
\end{figure}
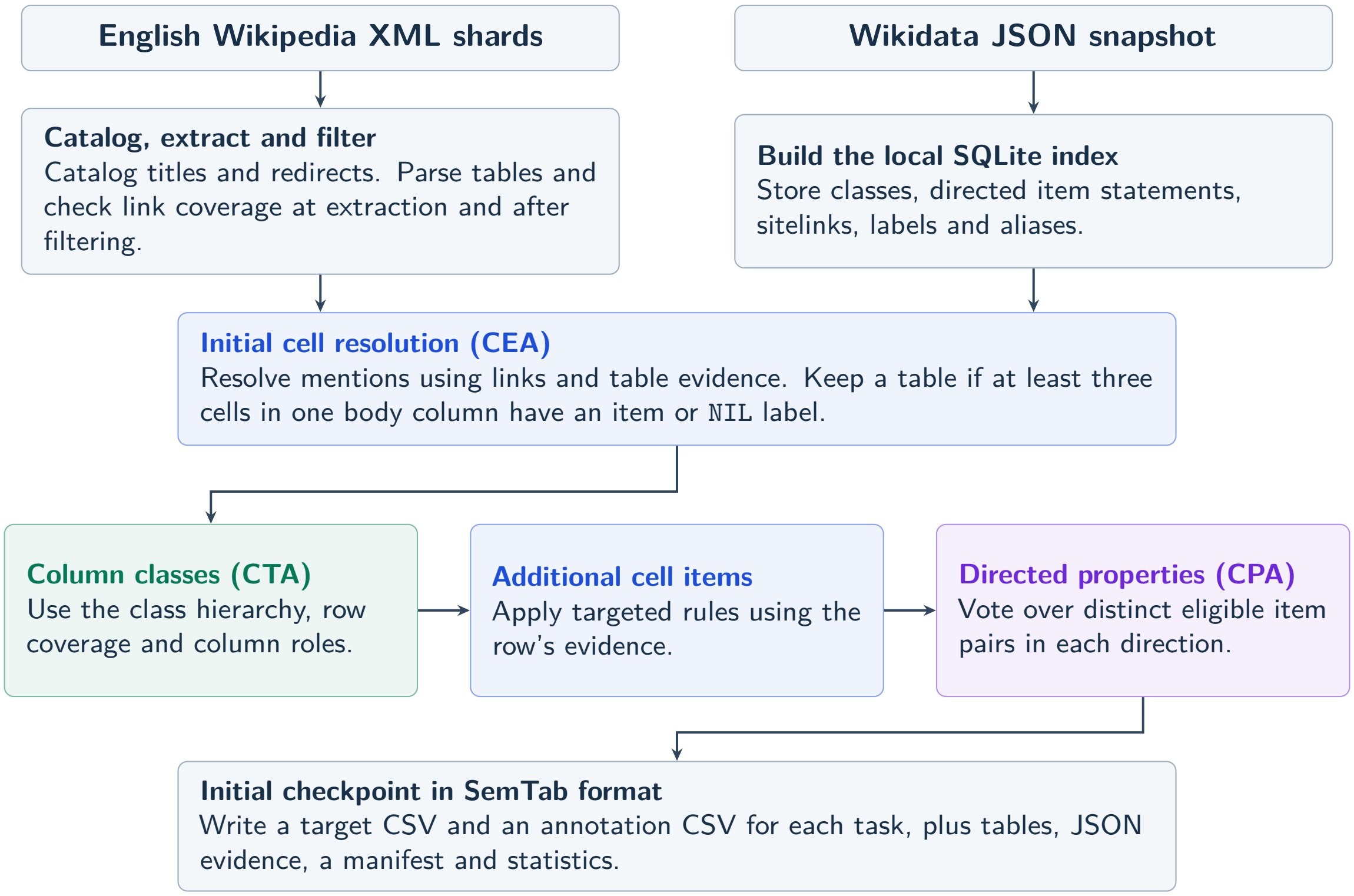

The exporter writes two comma-separated value (CSV) files for each task. The first lists the tables and positions to annotate. The second adds labels at those positions (Section~\ref{sec:task-files}). Figure~\ref{fig:pipeline} shows how we built the initial checkpoint. Section~\ref{sec:archive-refinement} describes how we refined it to produce the final archive.

\subsection{Snapshots and indexing}
The archive manifest identifies 19 Extensible Markup Language (XML) shards from the English Wikipedia snapshot of 1 November 2026 and the Wikidata JSON dump of 23 November 2026.\footnote{%
Wikidata JSON dump used in the export.\newline
\url{https://dumps.wikimedia.org/wikidatawiki/entities/20261123/wikidata-20261123-all.json.bz2}\newline
Wikidata database download documentation.\newline
\url{https://www.wikidata.org/wiki/Wikidata:Database_download}} The snapshots are 22 days apart, so a page and its sitelink can describe different states of the underlying resources. We used the table text, headers and captions without augmentation. Some rules also use the page title or other tables on the page. We excluded surrounding prose.

For each Wikipedia shard, we checked the filename and SHA-256 checksum against Wikimedia's list.\footnote{%
Wikimedia checksum list for the 1 November 2026 English Wikipedia current-content export.\newline
\url{https://dumps.wikimedia.org/other/mediawiki_content_current/enwiki/2026-11-01/xml/bzip2/SHA256SUMS}} For the compressed Wikidata dump, we verified Wikimedia's published SHA-1 checksum and computed a SHA-256 checksum as well. The supplement lists the filename, size and SHA-256 checksum of each input file.

With \texttt{--complete-wiki} enabled, the parser builds a shared catalog of titles and redirects across all shards. The completeness declaration allows an absent title to produce a \nil{} label.

We reconstructed a list of \res{conflicts} absent titles for which we withhold automatic \nil{} labels. The original list was unavailable. We recovered \res{historical_titles} titles from unresolved links in an earlier audited archive. Another \res{later_titles} titles initially marked \nil{} had exact English sitelinks in the later Wikidata snapshot. A later sitelink does not establish that the article existed on 1 November. Neither list supplies a replacement item.

A local SQLite index stores Wikidata sitelinks for the selected edition, labels, aliases, English descriptions, instance-of statements (\pid{P31}), subclass-of statements (\pid{P279}) and directed item-to-item statements \citep{Vrandecic2014Wikidata}. For each subject and property, the builder selects the highest non-deprecated rank and retains the item-valued claims at that rank. We used schema~2, which also indexes sitelink badges for intentional redirects.

\newenvironment{mammowalkthrough}[2]{%
  \par\addvspace{6pt}\noindent\begin{minipage}{\linewidth}%
  \mammotablayout\setlength{\tabcolsep}{5pt}\colorlet{mammoAccent}{#1}%
  \tableheading[#1]{#2}\par\smallskip\noindent\ignorespaces
}{\end{minipage}\par\addvspace{6pt}}

\subsection{Table extraction and cleaning}
\label{sec:table-cleaning}

\begin{figure}[!ht]
\centering
\includegraphics[width=\linewidth]{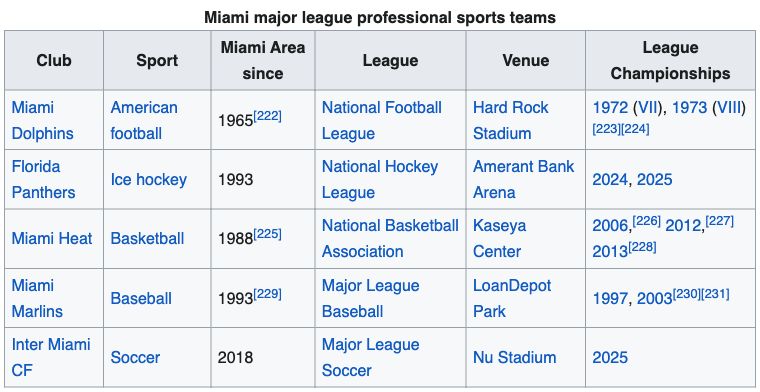}
\caption{The six columns of the Miami sports table before extraction and filtering. The screenshot reproduces part of English Wikipedia revision 1381884688. Wikipedia contributors, CC BY-SA 4.0.}
\label{fig:miami-source}
\end{figure}

Figure~\ref{fig:miami-source} shows the source of the Miami example in Figure~\ref{fig:miami}. The panels below follow table \texttt{enwiki-53846-7} from its source markup to the stored CEA, CTA and CPA annotations. We number body rows and columns from zero and abbreviate \emph{Miami Area since} and \emph{League Championships} as \emph{Area since} and \emph{League titles}.

\paragraph{Parsing and text normalization.}
The extractor selects \texttt{wikitable} blocks from non-redirect articles in the main namespace. A table must contain a wikilink or a supported template that can supply one. The parser expands row and column spans, separates the initial column headers from the body and handles row-scoped headers as body cells. It discards empty and header-only tables and tables exceeding 10,000 expanded rows including headers, 1,000 columns or 200 header rows. For retained tables, it pads shorter rows to the common width and records the source page identifier and any caption.

The extractor replaces source line breaks with spaces and uses \texttt{wikitextparser} to locate tags and templates. It removes citations, note templates and hidden spans, then extracts visible arguments from supported display templates. For example, it keeps the first argument of \texttt{nowrap} or \texttt{nobreak}, the display argument of \texttt{sort} and the text within whole-cell \texttt{small}. English \texttt{sortname} preserves the displayed name and honors explicit link options. Abbreviation templates can preserve the short form shown in a header.

Beautiful Soup replaces HTML \texttt{<br>} tags with spaces and extracts the visible text. The cleaner unwraps the numeric argument of \texttt{formatnum} and converts remaining wiki markup to plain text. It removes residual markup, normalizes non-breaking spaces and en dashes, removes display artifacts such as daggers and empty delimiters, and trims surrounding whitespace.

\begin{mammowalkthrough}{mammoInk}{Miami after text normalization}
The parser finds one header row and five body rows, and the cleaner removes ten reference tags. The first row shows the year and championship text after citation removal.\par\smallskip\noindent
\begin{tabularx}{\linewidth}{r L{.13\linewidth} L{.125\linewidth} L{.10\linewidth} L{.16\linewidth} L{.15\linewidth} Y}
\toprule
\rowcolor{mammoTint}
\tableheading{Row} & \tableheading{Club} & \tableheading{Sport} & \tableheading{Area since} &
\tableheading{League} & \tableheading{Venue} & \tableheading{League titles}\\
\midrule
0 & Miami Dolphins & American football & 1965 & National Football League & Hard Rock Stadium & 1972 (VII), 1973 (VIII)\\
1 & Florida Panthers & Ice hockey & 1993 & National Hockey League & Amerant Bank Arena & 2024, 2025\\
2 & Miami Heat & Basketball & 1988 & National Basketball Association & Kaseya Center & 2006, 2012, 2013\\
3 & Miami Marlins & Baseball & 1993 & Major League Baseball & LoanDepot Park & 1997, 2003\\
4 & Inter Miami CF & Soccer & 2018 & Major League Soccer & Nu Stadium & 2025\\
\bottomrule
\end{tabularx}
\end{mammowalkthrough}

\paragraph{Link selection and source recovery.}
The default rule keeps one exposed wikilink whose displayed label matches the visible cell text after whitespace and dagger normalization. Targeted exceptions recover article links from cells with decorative images, linked district qualifiers or a separate lifespan or birth year. Archived country-data templates supply links for flag cells and can corroborate an exact adjacent country name under a geographic heading. When the parser mistakes a link pipe for a cell delimiter, the extractor can recover the authored label and target if the remaining text matches. Reparsing source markup can also recover an omitted party-colour swatch and its adjacent party cell. The pipeline clears selected navigation links for score, match-side and placement cells while retaining their displayed values.

\begin{mammowalkthrough}{mammoCea}{Miami after link selection}
Of the 32 source wikilinks outside references, 21 supply a retained link. Four links in the Dolphins' championship cell yield an empty link field, and Inter Miami's \texttt{2025} retains the single authored target \nolinkurl{MLS_Cup_2025}. A dash denotes an empty link field.\par\smallskip\noindent
\def\UrlBreaks{\do\_}%
\begin{tabularx}{\linewidth}{r L{.137\linewidth} L{.128\linewidth} L{.08\linewidth} L{.17\linewidth} L{.15\linewidth} Y}
\toprule
\rowcolor{mammoCea!6!white}
\tableheading{Row} & \tableheading{Club} & \tableheading{Sport} & \tableheading{Area since} &
\tableheading{League} & \tableheading{Venue} & \tableheading{League titles}\\
\midrule
0 & \nolinkurl{Miami_Dolphins} & \nolinkurl{American_football} & \textemdash & \nolinkurl{National_Football_League} & \nolinkurl{Hard_Rock_Stadium} & \textemdash\\
1 & \nolinkurl{Florida_Panthers} & \nolinkurl{Ice_hockey} & \textemdash & \nolinkurl{National_Hockey_League} & \nolinkurl{Amerant_Bank_Arena} & \textemdash\\
2 & \nolinkurl{Miami_Heat} & \nolinkurl{Basketball} & \textemdash & \nolinkurl{National_Basketball_Association} & \nolinkurl{Kaseya_Center} & \textemdash\\
3 & \nolinkurl{Miami_Marlins} & \nolinkurl{Baseball} & \textemdash & \nolinkurl{Major_League_Baseball} & \nolinkurl{LoanDepot_Park} & \textemdash\\
4 & \nolinkurl{Inter_Miami_CF} & \nolinkurl{Soccer} & \textemdash & \nolinkurl{Major_League_Soccer} & \nolinkurl{Nu_Stadium} & \nolinkurl{MLS_Cup_2025}\\
\bottomrule
\end{tabularx}
\end{mammowalkthrough}

\paragraph{Column and row filtering.}
By default, the filter removes columns whose body cells have identical normalized text, even when their links differ. The trade-off is a loss of context. A constant country name can help distinguish cities that share a name. The filter also removes columns that are more than half empty, contain file, help or project-page markers, or contain only Wikidata item identifiers in their populated cells. A blank, a hyphen or the literal \texttt{None} counts as empty.

Next, the filter drops body rows that are more than half empty or have at least two cells without retained links containing the substring \emph{total} in the retained columns. It also drops a row with at least two retained cells when all their trimmed texts are identical and their links identify at most one normalized article title. Before resolving entities, the pipeline can remove repeated campaign buttons from unheaded election layouts. It drops a row if a retained cell displays a Wikidata item identifier and contains a direct Wikidata item link. Column and row selections are applied consistently to text, links, headers and related evidence. Filtering rows can leave a retained column constant.

Three exceptions depend on the source identifier and layout. Two lists of presidents retain a constant party column because all its cells explicitly link to the same party. A Manitoba merger table retains rows with repeated municipality names when another source column identifies a merging town or village. The manifest lists all three identifiers.

At extraction and after filtering, at least one body column must contain at least three retained links. After the initial cell-resolution pass, the generator checks the threshold again using cells assigned a Wikidata item or \nil{}. This third check precedes column typing and subsequent row-based item inferences. The Miami filter retains body rows 0--4 and columns 0--5. Four columns meet the three-link threshold, including the League column omitted from Figure~\ref{fig:miami}.

\begin{mammowalkthrough}{mammoCea}{Miami after row and column filtering}
\begin{tabularx}{\linewidth}{L{.34\linewidth}*{6}{>{\centering\arraybackslash}X}}
\toprule
\rowcolor{mammoCea!6!white}
\tableheading[mammoCea]{Column index} & 0 & 1 & 2 & 3 & 4 & 5\\
\midrule
Links at extraction & 5 & 5 & 0 & 5 & 5 & 1\\
Links after filtering & 5 & 5 & 0 & 5 & 5 & 1\\
\bottomrule
\end{tabularx}
\end{mammowalkthrough}

\subsection{Cell decisions and the target set}
For a retained Wikipedia link, the resolver decodes percent escapes and HTML character references, standardizes whitespace, underscores and Unicode composition, and separates the article title from its section anchor. Section anchors remain case-sensitive after normalization. The title catalog follows redirects across shards. A unique sitelink supplies a direct candidate. For a redirect with its own item, the resolver first checks the intentional-redirect badge. It can also retain the item if the redirect title matches its label or an alias. A retained direct link to Wikidata can supply an item already present in the index.

An exact section-specific redirect or other corroborating evidence may identify the displayed referent. If section evidence leaves the referent uncertain, the host article's item can remain a candidate. The resolver applies checks for lists, disambiguation pages and selected column roles.

Title repair can remove comments and direction marks or restore a title from recognized markup, such as a template that renders an okina or a link pipe. The displayed value, verified section or column role must corroborate the repair before the resolver assigns an item. For ambiguous candidates, we count direct types and their ancestors among uniquely resolved cells in the same column, excluding purely lexical matches and selected property-based inferences. The \texttt{country\_topic} status described below remains eligible. A candidate's score is the sum of those counts over its own types and ancestors. Only a unique positive maximum resolves the ambiguity. This step uses the full hierarchy. Role checks can recover a rugby position named in a linked section or a country of origin when the displayed name and row subject's unique \pid{P495} value agree. Venue recovery can combine a graph statement with a matching explicit link elsewhere in the column. The per-cell resolution status records the resulting evidence category.

\paragraph{Resolving residual ambiguity from column evidence.}
\label{sec:column-evidence}
If the type scores fail to select one of two to twelve indexed candidates, the resolver looks for a single interpretation. It compares Wikidata descriptions with the heading and caption, ignoring common terms and words already in the mention. Textual evidence requires a match on the entire single-word heading, an uppercase acronym of at least three letters or at least two contextual words. Ordinary words must have at least four letters. The resolver also takes the first four eligible cells in the column in row order, then removes duplicate items. Eligibility follows the type scorer's rule for uniquely resolved examples. A sport or occupation must occur for at least two distinct example items representing a strict majority of the example items. When occupation alone supports the proposal, a role term must appear in the candidate description and in descriptions of a majority of the examples.

The resolver intersects the sets of candidates supported by the available evidence. If no description matches the text, the resolver relies on sport and occupation evidence alone. A contradictory sport or occupation blocks the assignment if candidates have data for that property but none matches. If all candidates lack that property, the resolver skips that constraint. The remaining evidence must select one item whose name or alias matches the cell and whose description is nonempty and distinct. When relying on a sport without a textual match, the resolver also checks competitors whose descriptions name the sport but whose sport statements are missing. The generator assigns the item with status \texttt{column\_evidence} or abstains. The optional model check evaluated in Section~\ref{sec:gguf} is disabled in this release.

\paragraph{Absent titles and unresolved cells.}
In a catalog declared complete, a missing normalized article title can produce \nil{} if the title contains no colon and is absent from the reconstructed exclusion list. A conflicting title or a redirect with no resolvable endpoint stays unresolved. With a partial catalog, an indexed sitelink may still supply a candidate for a title absent from the local dump. An existing article without a supported item stays unresolved. The \nil{} label records the absence of an eligible Wikipedia title, even when the mention has a plausible Wikidata referent.

CEA target selection is a separate export decision. In the initial export, a qualifying item or \nil{} label makes the entire body column a target. The rule excludes items with designated row-inference statuses from that trigger. The final export also excludes transferred items and items assigned by review to unlinked cells from this trigger. An item resolved by the column rule can trigger column-wide targeting and supply type evidence for CTA. It never votes in CPA. In a column without a qualifying label, the exporter targets only cells with a retained link or an assignment. A targeted cell without an item or \nil{} receives \unknown{}. In Miami, one link-based item makes all five championship cells targets. The other four championship cells receive \unknown{}. The year column stays outside the task.

\begin{mammowalkthrough}{mammoCea}{Miami CEA output}
The dash denotes a cell outside the task. The body contains 21 Wikidata item assignments, four \unknown{} labels, zero \nil{} labels and five cells outside the CEA target set.\par\smallskip\noindent
\begin{tabularx}{\linewidth}{r Y Y Y Y Y Y}
\toprule
\rowcolor{mammoCea!6!white}
\tableheading{Row} & \tableheading{Club} & \tableheading{Sport} & \tableheading{Area since} &
\tableheading{League} & \tableheading{Venue} & \tableheading{League titles}\\
\midrule
0 & \qid{Q223243} & \qid{Q41323} & \textemdash & \qid{Q1215884} & \qid{Q864339} & \unknown{}\\
1 & \qid{Q204623} & \qid{Q41466} & \textemdash & \qid{Q1215892} & \qid{Q795526} & \unknown{}\\
2 & \qid{Q169138} & \qid{Q5372}  & \textemdash & \qid{Q155223} & \qid{Q420129} & \unknown{}\\
3 & \qid{Q652879} & \qid{Q5369}  & \textemdash & \qid{Q1163715} & \qid{Q1368138} & \unknown{}\\
4 & \qid{Q16844931} & \qid{Q2736} & \textemdash & \qid{Q18543} & \qid{Q17018920} & \qid{Q132816720}\\
\bottomrule
\end{tabularx}
\end{mammowalkthrough}

\subsection{Column classes}
The general type rule combines direct instance-of statements (\pid{P31}) with ancestors up to three subclass-of steps (\pid{P279}) away. Each cell contributes at most one vote per class. For a column with \(n\) body rows, a candidate needs support from at least \(\lceil n\tau(n)\rceil\) rows, where
\begin{equation}
 \tau(n)=\min\left(1,\,0.6+\frac{0.4}{\max(n-2,1)}\right).
 \label{eq:threshold}
\end{equation}
The minimum is three of three rows, four of five or seven of ten. When items repeat and the column has at least three distinct assigned items, at least half the distinct items must also support a candidate. The cell record retains the original direct type evidence. An exported candidate must exist in the index.

\paragraph{Choosing among eligible classes.}
A class is direct when at least one cell supplies it through \pid{P31}. A class reached only by following \pid{P279} from direct types is inherited. Among eligible direct classes the selector ranks by row coverage, then by the number of distinct ancestors. If only inherited classes qualify, it ranks by ancestor count and then coverage. A remaining tie favors the smaller numeric item identifier. The ancestor count follows the full hierarchy, while each cell's votes follow at most three subclass steps.

\begin{mammowalkthrough}{mammoCta}{Illustrative CTA ranking for a five-row column}
Suppose classes \(A\) and \(B\) have two and six distinct ancestors, respectively, and neither is a subclass of the other. Both classes reach the four-row threshold in each case.\par\smallskip\noindent
\begin{tabularx}{\linewidth}{L{.21\linewidth} c c Y}
\toprule
\rowcolor{mammoCta!6!white}
\tableheading{Evidence} & \tableheading{Rows for \(A\)} & \tableheading{Rows for \(B\)} & \tableheading{Selection}\\
\midrule
Both direct & 5/5 & 4/5 & \(A\) covers more rows.\\
Both direct & 4/5 & 4/5 & \(B\) has more ancestors at equal coverage.\\
Both inherited & 5/5 & 4/5 & \(B\) has more ancestors, the first criterion for inherited classes.\\
\bottomrule
\end{tabularx}
\end{mammowalkthrough}

The selector can refine its choice if a single most-specific eligible subclass preserves every supporting cell. Suppose five of six items are typed as \emph{soccer team} and one only as \emph{sports team}. Both classes clear the 70\% threshold for six rows. The selector retains the broader class to keep the sixth row's evidence.

If the full-column rule yields no class, the selector can exclude rows whose item field is empty and whose cell text is a recognized missing-value marker, then recompute the threshold. A sparse-column candidate still needs at least three distinct supporting items whose cell text contains a letter and matches an indexed label or alias of the item. In literal year columns, recognized annual-event links are excluded from voting. Role checks can use occupation statements (\pid{P106}) in actor columns, language statements (\pid{P364}) for linked films and composer statements (\pid{P86}) in film credits. For composer roles the generator can refine the class using other tables on the same page. Each retained column receives a CTA target. The export writes \unknown{} if no class was selected.

The generator can add certain cell items after the table-level class selection. These row-based rules infer, for example, a country of origin, a film or a venue from other evidence in the same row. Their statuses make those items ineligible as endpoints in the subsequent CPA vote. An exact replay of class selection requires the input evidence at the time of selection, the class hierarchy and the applicable role rules.

\begin{mammowalkthrough}{mammoCta}{Miami CTA output}
\begin{tabularx}{\linewidth}{Y Y Y Y Y Y}
\toprule
\rowcolor{mammoCta!6!white}
\tableheading{Club (0)} & \tableheading{Sport (1)} & \tableheading{Area since (2)} &
\tableheading{League (3)} & \tableheading{Venue (4)} & \tableheading{League titles (5)}\\
\midrule
Sports team\newline\qid{Q12973014} & Sport\newline\qid{Q349} & \unknown{} &
Professional sports league\newline\qid{Q15991290} & Stadium\newline\qid{Q483110} & \unknown{}\\
\bottomrule
\end{tabularx}
\end{mammowalkthrough}

\subsection{Directed properties}
MammoTab~25 selected the most frequent predicate among the relations retrieved via LamAPI \citep{Avogadro2023LamAPI,Cremaschi2026MammoTab25}. For each pair of columns, the alpha generator collects rows with eligible Wikidata items in both columns. It evaluates the two directions separately and counts repeated item pairs once per direction. Each eligible pair can vote once for each indexed property connecting the items in that direction. Pairs with no matching statement still contribute to the denominator.

We exclude items inferred from a property of another cell in the same row, as well as items supplied by the column disambiguation rule, transfers, contextual review or generic basketball guard assignments. A country identified from a separate topic article remains eligible. For example, a cell displaying \emph{Sweden} in a \emph{Country} column may link to \emph{Wind power in Sweden}. The resolver assigns Sweden with status \texttt{country\_topic} if the cell text, the article title and the article's sole \emph{country} value (\pid{P17}) all identify Sweden. The supplement lists the exact statuses for CEA targeting and CPA eligibility.

The baseline requires at least two distinct pairs, a strict majority and a unique lead. With five pairs, a property with three votes qualifies if every other property has at most two. The same pair can support several properties, so two properties can tie at three votes and the baseline abstains. Header and context checks can veto a candidate when its meaning conflicts with the column role. For example, a birthplace statement can connect a person to a place that the table identifies as a constituency.

\paragraph{Resolving a tie in Olympic results.}
A narrow exception applies to chronological summaries of the Summer and Winter Olympics in English Wikipedia. Consider a table with columns headed \emph{Event} and \emph{Gold medalist(s)}. Suppose two distinct event--athlete pairs both support \emph{participant} (\pid{P710}) and \emph{winner} (\pid{P1346}), and no other property has unanimous support. The medalist heading breaks the tie in favor of \emph{winner}, from event to athlete. A generic competitor heading, a third unanimously supported property or an additional pair that supports neither would leave this example unresolved. The exception changes only how the selector breaks a tie. The generator still checks for conflicts between the proposed property and the column roles indicated by the headings and row values (Section~\ref{sec:archive-refinement}).

The index omits statement qualifiers such as start and end times. For a season or event table, semantic verification therefore also requires checking when the statement applies. The task files list assigned directions. The status of an absent reverse direction remains open.

\begin{mammowalkthrough}{mammoCpa}{Miami CPA output}
The export contains six ordered assignments. Club and Venue appear in both directions, with a different property in each direction.\par\smallskip\noindent
\begin{tabularx}{\linewidth}{L{.40\linewidth} L{.14\linewidth} Y}
\toprule
\rowcolor{mammoCpa!6!white}
\tableheading{Directed column pair} & \tableheading{Property ID} & \tableheading{Property label}\\
\midrule
Club (0) \(\to\) Sport (1) & \pid{P641} & sport\\
Club (0) \(\to\) League (3) & \pid{P118} & league or competition\\
Club (0) \(\to\) Venue (4) & \pid{P115} & home venue\\
League (3) \(\to\) Sport (1) & \pid{P641} & sport\\
Venue (4) \(\to\) Club (0) & \pid{P466} & occupant\\
Venue (4) \(\to\) Sport (1) & \pid{P641} & sport\\
\bottomrule
\end{tabularx}
\end{mammowalkthrough}

\subsection{From the checkpoint to the release}
\label{sec:archive-refinement}
The initial build produced \res{checkpoint} candidate tables. Before the final corrections, applying the quality criteria with the column disambiguation rule disabled retained \res{screen_tables} and excluded \res{off_excluded}. The final build was incremental. In the retained tables we screened \res{off_linked} cells with unresolved links and \res{off_reviewed} with previously reviewed links. Initial lookup returned multiple candidates for \res{off_multiple} cells in \res{off_rescreened} tables. Reannotating those tables yielded \res{screened_common} requests for disambiguation in \res{off_candidate_tables} tables.

We checked all \res{off_excluded} exclusions. Some tables failed extraction or had structural defects that a new item could not remedy. We replayed the annotator on the remaining \res{off_replayed} tables and found \res{screened_reconsidered} further requests. This search stops at the checkpoint. It cannot recover tables discarded earlier in the initial build.

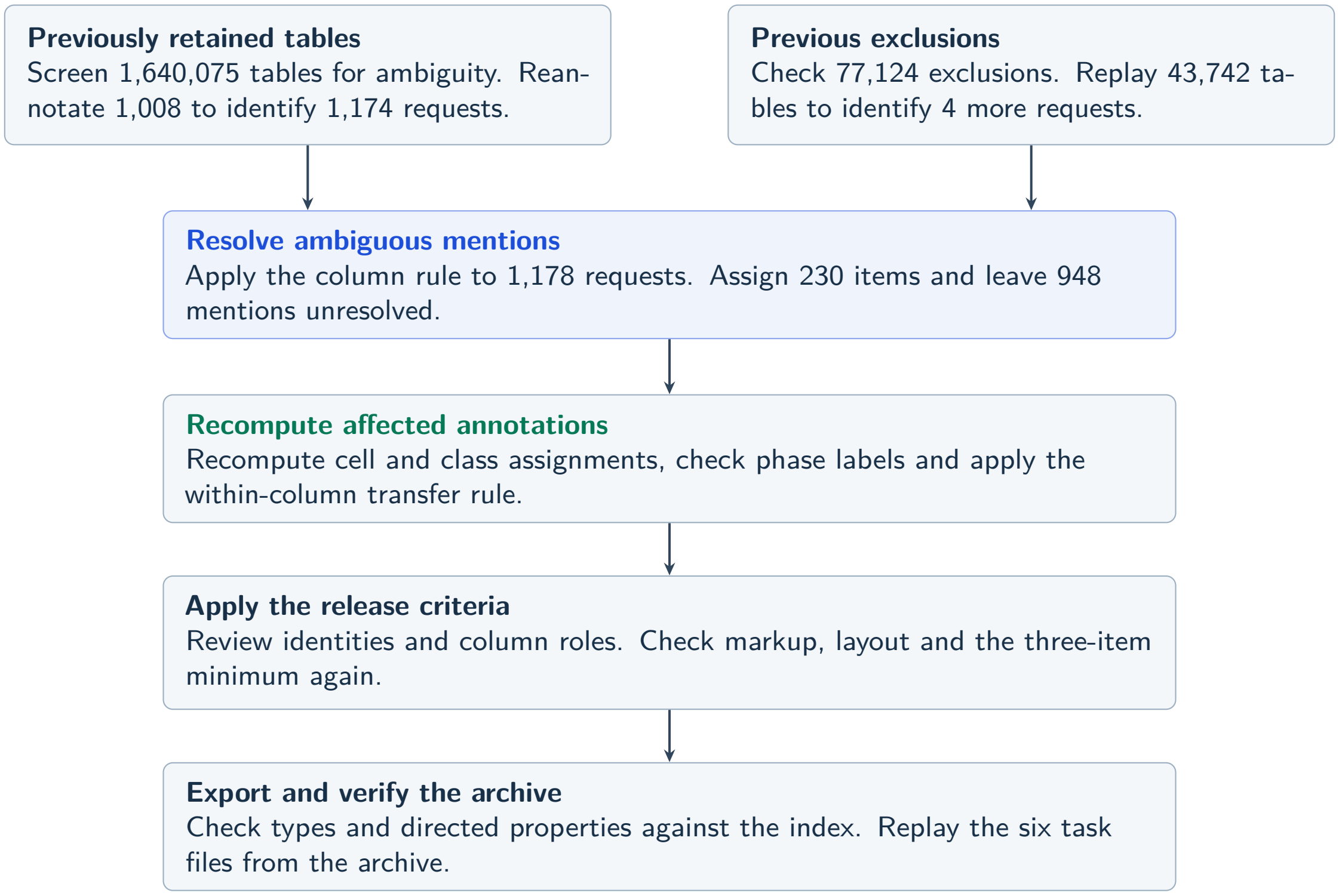
\begin{figure}[!ht]
\centering
\begin{tikzpicture}[
    x=1pt, y=1pt,
    refinement step/.style={
      draw=mammoLine, fill=mammoTint, rounded corners=3pt, align=left,
      font=\footnotesize\sffamily, text=mammoInk, inner xsep=7pt, inner ysep=6pt
    },
    refinement branch/.style={refinement step, text width=177pt, minimum height=44pt},
    refinement main/.style={refinement step, text width=305pt},
    refinement flow/.style={draw=mammoText, line width=0.75pt, -{Stealth[length=4pt,width=3.5pt]}}
  ]
  \node[refinement branch] (kept) at (109,0) {\textbf{Previously retained tables}\\
    Screen \res{screen_tables} tables for ambiguity. Reannotate \res{off_rescreened} to identify \res{screened_common} requests.};
  \node[refinement branch] (excluded) at (337,0) {\textbf{Previous exclusions}\\
    Check \res{off_excluded} exclusions. Replay \res{off_replayed} tables to identify \res{screened_reconsidered} more requests.};
  \node[refinement main,draw=mammoCea!51!white,fill=mammoCea!7!white] (review) at (223,-63) {
    \textbf{\textcolor{mammoCea}{Resolve ambiguous mentions}}\\
    Apply the column rule to \res{screened} requests. Assign \res{rule_assignments} items and leave \res{all_insufficient} mentions unresolved.};
  \node[refinement main] (types) at (223,-121) {
    \textbf{\textcolor{mammoCta}{Recompute affected annotations}}\\
    Recompute cell and class assignments, check phase labels and apply the within-column transfer rule.};
  \node[refinement main] (output) at (223,-179) {
    \textbf{Apply the release criteria}\\
    Review identities and column roles. Check markup, layout and the three-item minimum again.};
  \node[refinement main] (check) at (223,-237) {
    \textbf{Export and verify the archive}\\
    Check types and directed properties against the index. Replay the six task files from the archive.};
  \draw[refinement flow] (kept.south) -- (kept.south |- review.north);
  \draw[refinement flow] (excluded.south) -- (excluded.south |- review.north);
  \draw[refinement flow] (review.south) -- (types.north);
  \draw[refinement flow] (types.south) -- (output.north);
  \draw[refinement flow] (output.south) -- (check.north);
\end{tikzpicture}
\caption{Incremental generation from the quality assessment of the checkpoint. Only affected tables require fresh annotation. The export checks cover every retained table.}
\label{fig:refinement}
\end{figure}

Figure~\ref{fig:refinement} shows how the two groups enter the final export. We reannotated tables with disambiguation requests and reused the other records, including tables with earlier review decisions. The reannotated tables were disjoint from the review ledger and required no composer evidence from other tables. A table qualifies for the final archive if it passes the markup and layout checks and has at least three item assignments in one body column. Repeated items count. Headers and \nil{} labels do not.

\paragraph{Contextual review of ambiguous cells.}
Before the incremental build, we inspected cases flagged by conflicting links, repeated names and mismatches between an item and its column heading. A link can resolve exactly and still identify the wrong referent. For example, in a table of video games, \emph{Made in Spain} in a developer column denotes a studio, whereas the linked article describes a mark of origin.\footnote{%
See the Developer column of \texttt{enwiki-1013589-1}. MobyGames lists the studio's credits.\newline
\url{https://www.mobygames.com/company/5609/made-in-spain/}\newline
Wikipedia article linked in the table.\newline
\url{https://en.wikipedia.org/wiki/Made_in_Spain}} The initial review ledger records decisions for \res{reviewed_cells} cells in \res{review_tables} tables by table identifier and body coordinates. A separate assessment of the column rule's assignments appears in Section~\ref{sec:review-results}.

We checked replacement items against the indexed direct types, preserved the original link and withheld the item when the referent remained uncertain. In affected columns, we cleared class candidates, selected classes and incident CPA directions. Items assigned by review are ineligible as transfer donors and as endpoints when reconstructing CPA eligibility.

\paragraph{Transferring an item within a column.}
We group equal body values within a column after Unicode NFC normalization and whitespace collapse, preserving case. We require at least three characters and one letter, excluding placeholders such as \emph{Unknown} and \emph{TBD}. Consecutive identical values form a single run, since expanding a row span can create several copies of one link.

Every linked occurrence of the value must point directly to the same item, with a normalized article title equal to the displayed value and no section fragment. A redirect, unresolved link, \nil{} or conflicting item blocks transfer. We require two separate linked runs. One linked run suffices for a multiword name when every donor lists human (\qid{Q5}) as a direct type. In either case we block a transfer from an all-human set of donors if the final heading names a role such as \emph{Birthplace}, \emph{City} or \emph{Manufacturer}. We match a fixed list of English headings after case folding and whitespace normalization.

A recipient must have status \texttt{unlinked}, an empty item field and no retained link anywhere in its run. A decision to withhold an item during review takes precedence. The rule copies the first donor's direct types, leaves the link empty and records \texttt{column\_repeat}. The donor already makes the entire column a CEA target. The transfer fills a CEA assignment while preserving the stored column class. Transferred items are excluded when reconstructing eligible pairs for the CPA evidence analysis.

For example, row 6 of the Player column in \texttt{enwiki-12196481-8} links the name Sparky Lyle to \qid{Q7573735}. Row 10 repeats the name without a retained link. The exact title and direct human type allow the second mention to inherit the item.

\paragraph{Withholding conflicting labels.}
A link to a tournament section can identify the host article even when the displayed value denotes a group or round. In a \emph{Group} or \emph{Round} column, the phase check can withhold the season class \qid{Q27020041}. Every typed cell must have a recognized phase label matching its section link. At least two distinct phase labels and sections must share a title and item with a direct season type. Evidence of a dedicated group type blocks the exclusion. The candidate list remains available.

We also withhold place of birth (\pid{P19}) for a final heading of \emph{Residence} or \emph{District home} unless the header path mentions birth. In film tables with a title column, a director paired with \emph{Production country} supplies no citizenship label (\pid{P27}). We check six further properties for incompatible roles. For example, first and second place in a competition provide no evidence of diplomatic relations between the countries (\pid{P530}). Similarly, a column of opponents in a record of both wins and losses cannot consistently denote the winner (\pid{P1346}). These checks combine headings, table layout and, for selected rules, row values or article titles. They suppress assignments without proposing an alternative property.

\paragraph{Final correction pass.}
We applied a second, fixed set of changes to the deterministic export. We checked namesakes against the role in the row, the source revision and identifying details such as dates and family relationships. We withheld the label when these checks ruled out the assigned item without identifying a reliable replacement. A conflicting year of birth or father could also block a copied item. For columns with a misleading header, we compared the extracted structure with the source markup and restored row-specific headings or years where the source supported them. We reevaluated the affected types and property directions and reapplied the minimum item count. The supplement records each affected table in \href{https://github.com/unimib-datAI/mammotab/blob/69fc18e0cd0efd056761150beef7dff714b66e31/paper/anc/refinements.tsv}{\nolinkurl{anc/refinements.tsv}}.

\paragraph{Re-export and verification.}
The exporter recalculates CEA targets, reads the remaining classes and writes the surviving CPA directions. During export, the verifier checks the stored direct types against the index, checks selected class identifiers and recomputes directed properties from graph votes and the recorded exclusions. A subsequent replay reads only the archive. Section~\ref{sec:design} describes the distinction between these checks.

\pagebreak[3]
\section{Dataset format and profile}
\label{sec:dataset}

A table identifier connects each annotation to its source. In \texttt{enwiki-53846-7}, the three components denote the edition, the page ID and the table's one-based position among those the parser found before filtering. The positions can have gaps. Coordinates within the exported table start at zero.

\subsection{Table files and task coordinates}
\label{sec:task-files}
Each table has a CSV file in \texttt{tables/} and a JSON record in \texttt{json/} with the same identifier. The CSV lists body rows under \texttt{col0}, \texttt{col1}, and so on. The JSON preserves the edition, page ID, title, cleaned headers and caption. It omits the article revision ID. Its aligned matrices store text, links, resolution statuses, item IDs and direct types. Tags identify named-entity (\texttt{NE}) and literal (\texttt{LIT}) columns and give literal types. The \texttt{col\_type\_perfect} field stores selected CTA classes.

In tables with year separators, \texttt{section\_years} gives the year of each body row. For a table with more than one layout, consult \texttt{row\_header\_overrides} using the zero-based body row as a string. Where no override applies, use the general header if present. The CSV omits this context.

For evaluation, use the headerless CSVs in \texttt{target/} and their labeled counterparts in \texttt{gt/}. The JSON field \texttt{target\_col} lists only the most densely linked columns. In Miami it omits column~5 even though CEA targets all five cells in that column.

Each target row gives the table ID and zero-based coordinates in the filtered table. CEA uses body row and column, CTA uses column, and CPA uses subject column followed by object column. The annotation row appends a label. CEA and CTA encode each Wikidata item identifier (QID) as an entity IRI, while CPA uses bare property IDs. The JSON stores bare QIDs. CEA can also emit \nil{} or \unknown{}, and CTA can emit \unknown{}.

\par\medskip\noindent\begin{minipage}{\linewidth}
The CEA target \texttt{enwiki-53846-7,4,1} selects \emph{Soccer} in the fifth body row and second column (Figure~\ref{fig:miami}). In the parsed record from \nolinkurl{json/enwiki-53846-7.json}, the matrices include one source header row. Listing~\ref{lst:miami-cea} therefore maps body row~4 to JSON row~5.
\begin{lstlisting}[
  style=mammoListing, language=Python,
  caption={Checking the cell text and Wikidata item in the Miami table.},
  label={lst:miami-cea},
  keywordstyle=\bfseries\color{mammoCea}, stringstyle=\color{mammoCta}
]
json_row = len(record["header"]) + 4
assert record["text"][json_row][1] == "Soccer"
assert record["entity"][json_row][1] == "Q2736"
\end{lstlisting}
Listing~\ref{lst:miami-tasks} shows the corresponding item for \emph{Soccer}, the class for the Sport column and the \emph{home venue} relation from Club to Venue.
\begin{lstlisting}[
  style=mammoListing,
  caption={Example CSV rows from \texttt{gt/}, with task labels added for clarity.},
  label={lst:miami-tasks},
  morekeywords={[1]{CEA}}, keywordstyle={[1]\bfseries\color{mammoCea}},
  morekeywords={[2]{CTA}}, keywordstyle={[2]\bfseries\color{mammoCta}},
  morekeywords={[3]{CPA}}, keywordstyle={[3]\bfseries\color{mammoCpa}}
]
CEA  enwiki-53846-7,4,1,http://www.wikidata.org/entity/Q2736
CTA  enwiki-53846-7,1,http://www.wikidata.org/entity/Q349
CPA  enwiki-53846-7,0,4,P115
\end{lstlisting}
\end{minipage}\par

\subsection{Corpus and task coverage}
The release contains \res{tables} tables, \res{rows} body rows, \res{columns} columns and \res{cells} body cells. Of the tables, \res{with_header} retain a source header and \res{with_caption} have a caption. Structural tags identify \res{ne_cols} named-entity columns and \res{lit_cols} literal columns. These tags describe the content of a column. The separate CTA task asks which Wikidata class applies to it.

\begin{table}[!ht]
\caption{Task coverage in the release. \emph{Distinct IDs} gives the number of unique assigned identifiers. Each CPA target has an assigned property. Dashes mark inapplicable labels.}
\label{tab:profile}
\mammotablayout
\begin{tabularx}{\linewidth}{Yrrrrr}
\toprule
\rowcolor{mammoTint}
\tableheading{Unit} & \tableheading{Targets} & \tableheading{Assigned} & \tableheading{Distinct IDs} & \tableheading{\nil} & \tableheading{\unknown}\\
\midrule
\rowcolor{mammoCea!5!white}
\tableheading[mammoCea]{Cell (CEA)} & \res{CEA} & \res{items} & \res{distinct_items} & \res{nil} & \res{unknown}\\
\rowcolor{mammoCta!5!white}
\tableheading[mammoCta]{Column (CTA)} & \res{CTA} & \res{typed} & \res{classes} & --- & \res{untyped}\\
\rowcolor{mammoCpa!5!white}
\tableheading[mammoCpa]{Directed pair (CPA)} & \res{CPA} & \res{CPA} & \res{properties} & --- & ---\\
\bottomrule
\end{tabularx}
\end{table}

CEA targets cover \res{CEA_pct} of body cells, and \res{items_pct} of targets receive a Wikidata item. CTA assigns a class to \res{typed_pct} of columns. CPA assigns at least one property in \res{tables_with_cpa_pct} of tables. The CPA files contain only assigned directions. Estimating coverage over all meaningful directions would require an independently defined set of candidate pairs.

\section{Evaluation design}
\label{sec:design}

We first checked whether readers could reconstruct the released files from the archive. We then varied the examples available for disambiguation, compared transfers with direct title lookup and measured how stricter filters changed the range of labels available for evaluation. These tests draw on the same evidence as the generator. We therefore examined how well the labels fit their context in a separate AI-assisted review.

\subsection{Archive checks}
We rebuilt the tables and all six task files from the archived JSON records and property assignments, without consulting the XML dumps or the Wikidata index. For each task file, we compared the SHA-256 checksum of the reconstructed file with that of the uncompressed original. We also checked for duplicate coordinates and for differences between the positions listed in the target and annotation files.

To detect repeated inputs, we grouped identical table bodies and compared their coordinates and labels after removing table IDs. We classified each table by its most serious inspection finding (Section~\ref{sec:limitations}).

\subsection{Column disambiguation}
\label{sec:gguf}

We compared three ways to handle ambiguous names. The baseline skipped column disambiguation, the reference accepted the rule's proposals, and the Qwen control required model confirmation. We measured CEA coverage in each export as the fraction of CEA targets assigned a Wikidata item.

None of the \res{proposal_tables} tables with disambiguation requests underwent later corrections. We could therefore hold those corrections fixed across all three conditions. Starting from the final release, we reversed the effects of the column rule to reconstruct the baseline. For the Qwen control, we applied the recorded vetoes to the final release.

We checked both reconstructions by applying the corrections directly to the original baseline and Qwen exports. In each condition, the two methods produced identical SHA-256 checksums for all six task files.

To separate the effect of example order from the choice of examples, we first reversed the order of the candidates, the selected examples or both. We then used the last four eligible cells instead of the first four, omitted all examples, or omitted the heading and caption. We kept candidate sets and prior type scores fixed and recomputed annotations and table inclusion.

The control used recorded decisions from Qwen2.5-0.5B-Instruct \citep{QwenGGUF}. The model saw the mention, heading, caption and descriptions of the examples and proposed item. It saw no identifiers or alternatives. It could answer only \texttt{YES} or \texttt{NO}. To test whether order affected confirmation, we reversed the example descriptions. We ran both orders with one model instance per pass and again with a fresh instance per call. The supplement documents the prompts and settings.

Three Codex agents checked confirmed identities against documentary sources, with the selected item and model response hidden. One agent handled all occurrences of each item. For rejected proposals, a separate Codex reviewer saw both the proposal and the decision.

\subsection{Masked links and actual transfers}
We kept each article's tables together. Page IDs divisible by five defined the validation set (\res{test_tables} tables), leaving \res{dev_tables} tables for development. We compared rules on development pages, but reviews in both sets informed the role checks. The evaluation is retrospective.

\paragraph{Masked links.}
For a name repeated in a column, we hid one contiguous run at a time, removing its votes and vetoes while keeping its text visible. We scored cells originally resolved by title or redirect when another run of the same eligible text retained a link. \emph{Coverage} is the fraction of these cells for which the rule predicted an item. \emph{Agreement} is the fraction of predictions matching the archived item. Each cell counts once, even when several share a decision.

We compared the final rule with two simpler rules that allow a single donor run and ignore heading restrictions. One requires all linked donors to resolve to the same item. The other also requires an exact title match without a section fragment. A separate baseline looks up the displayed text directly in the English sitelink index, accepting only a unique exact title after normalization.

\paragraph{Actual transfers.}
For cells that received an item without a retained link, we sought corroboration in other tables on the same validation page. We compared all title and redirect assignments with the same normalized text and nonempty heading, then relaxed the heading requirement. Under matching headings, we also checked how much corroboration remained after excluding links that repeated the donor's exact title lookup.

\subsection{Evidence for each task}
For CEA, we separated \unknown{} cells with a retained link from those without one. For CTA and CPA, we calculated the following measures over all $n$ body rows.

\paragraph{Column types.}
For column $j$ with assigned class $c$, let $T_{ij}$ contain the direct types of cell $(i,j)$. The number and fraction of direct matches are
\[
 d_j=\sum_{i=1}^{n}\mathbf{1}\{c\in T_{ij}\},\qquad D_j=d_j/n.
\]
We compared $D_j$ with the threshold $\tau(n)$ in Equation~\eqref{eq:threshold}. An inherited class can have no direct matches. We repeated the test excluding copied matches from the numerator.

\paragraph{Directed properties.}
For columns $j\rightarrow k$, let $I_{jk}$ contain the rows with eligible items in both columns (Section~\ref{sec:generation}) and $x_{ij}$ denote the item in cell $(i,j)$. The fraction of eligible rows and the number of distinct ordered pairs are
\[
 R_{jk}=\frac{|I_{jk}|}{n},\qquad
 m_{jk}=\left|\{(x_{ij},x_{ik}):i\in I_{jk}\}\right|.
\]
A repeated pair counts in every eligible row but only once in $m_{jk}$. An eligible pair may supply no vote for the property.

We checked \emph{country} (\pid{P17}) separately because the same property can play two roles. The resolver can use an energy article's \pid{P17} statement to identify a country, and the resulting pair can then vote for \pid{P17} between the columns. To see which assignments depended on this step, we excluded pairs containing a \texttt{country\_topic} item and checked whether at least two distinct pairs remained.

\subsection{Effects of filtering}
We filtered assignments by direct type coverage for CTA and by eligible rows and distinct pairs for CPA (Table~\ref{tab:shift}). We kept labels fixed and measured how many assignments and distinct labels remained. To compare the original and filtered label frequencies $p$ and $q$, we used total variation distance
\[
 \operatorname{TV}(p,q)=\tfrac12\sum_{\ell}|p_\ell-q_\ell|.
\]
The sum includes labels lost entirely. The distance ranges from zero for identical distributions to one for disjoint vocabularies.

To estimate how many labels a smaller sample alone would lose, we used two controls. For a filter retaining $K$ of $N$ assignments, the first draws $K$ assignments uniformly without replacement. The second keeps each page independently with probability $K/N$, retaining all its assignments. If label $\ell$ occurs $f_\ell$ times on $g_\ell$ pages, the expected numbers of lost labels are
\[
 E_{\mathrm{record}}=\sum_\ell\frac{\binom{N-f_\ell}{K}}{\binom{N}{K}},
 \qquad
 E_{\mathrm{page}}=\sum_\ell(1-K/N)^{g_\ell}.
\]
Only the first control fixes the sample size exactly.

\subsection{Semantic review}
\label{sec:semantic-methods}

After freezing the archive, we excluded \res{sem_excluded} pages involved in earlier samples, corrections, disputed identities, flagged property directions or conflicts between tables. Using a seeded hash, we selected \res{sem_n} positions on \res{sem_pages} pages. We sampled 200 transfers, then 60 direct title matches, 60 classes and 60 directed properties on disjoint sets of additional pages. Sampling units differed across tasks. In particular, pages with more candidate directions had more chances to enter the property sample.

Two instances of the same AI model separately interpreted the cell referent, column type or directed relation before seeing the labels. They shared the page and table context and some candidate information. We then checked the readings against the labels, source revisions, local index and selected external records. We distinguished ambiguous readings from incompatible ones.

We flagged season labels on competition phases, capital relations for host or largest cities, and citizenship relations for birth countries. A fourth check flagged home ground and ownership relations between opponents and match venues.

In a separate analysis, we reviewed \res{sem_roles} previously flagged property directions. We withheld the first verdict during a second reading of the examples and proposed roles. We assessed graph votes separately from column meaning. A property was incompatible if it reversed roles, linked unrelated attributes or required an unstated condition. Targeted searches for recurring mismatches could overlap the sample. These reviews left the archive unchanged.

\section{Results}
\label{sec:results}

\subsection{Selection and verification}
\noindent\begin{minipage}{\linewidth}
We retained \res{tables} of \res{checkpoint} tables. Table~\ref{tab:selection} lists the reasons for the \res{excluded} exclusions.\par\medskip
\captionof{table}{Table selection. Each excluded table counts once. A qualifying column contains at least three Wikidata item assignments in body rows.}
\label{tab:selection}
\mammotablayout
\begin{tabularx}{\linewidth}{Yr}
\toprule
\rowcolor{mammoTint}
\tableheading{Disposition} & \tableheading{Tables}\\
\midrule
Layout attributes or nested table syntax & \res{layout}\\
Items present, no qualifying column & \res{too_few_items}\\
No item assignments & \res{no_items}\\
Residual markup & \res{markup}\\
Initial annotation threshold failed on reprocessing & \res{annotation_threshold}\\
Extraction or filtering failed on reprocessing & \res{extraction_or_filter}\\
\midrule
\rowcolor{mammoCea!5!white}
\tableheading{Excluded} & \res{excluded}\\
\rowcolor{mammoCta!5!white}
\tableheading{Retained} & \res{tables}\\
\bottomrule
\end{tabularx}
\end{minipage}\par\medskip

Most excluded tables contained layout markup or lacked a column with enough resolved items. The final corrections affected \res{corr_tables} tables, including \res{corr_headers} with header or section changes. After the identity corrections, \res{corr_excluded} tables no longer qualified.

Using only the archived records, we reproduced the CSV and JSON files for every table byte for byte. Each of the six reconstructed task files had the same checksum as its archived counterpart. Across all three tasks, we checked \res{targets} records and found no duplicate or mismatched coordinates.

\subsection{Column disambiguation}
\label{sec:review-results}

The rule resolved \res{rule_assignments} of \res{screened} ambiguous mentions. The \res{admissions} tables newly admitted as a result brought in \res{added_existing} other item assignments, for a net gain of \res{delta_items}. This raised CEA coverage by \res{delta_pp} percentage points and added \res{delta_typed} column classes (Table~\ref{tab:model-effect}). The resolved mentions comprised just \res{sem_forms} distinct strings referring to \res{rule_qids} items. Evgeny Novikov and the IUCN category \emph{Critically Endangered} accounted for \res{rule_top_two} assignments.

\begin{table}[!htbp]
\caption{Task counts after applying the same corrections to each export. CEA coverage rounds to \res{items_pct} in all three conditions. The row labeled \emph{Additional CEA items} shows the gain over the baseline.}
\label{tab:model-effect}
\mammotablayout
\begin{tabularx}{\linewidth}{Yrrr}
\toprule
\rowcolor{mammoTint}
\tableheading{Measure} & \tableheading{Baseline} & \tableheading{Qwen control} & \tableheading{Rules (reference)}\\
\midrule
Tables & \res{off_tables} & \res{tables} & \res{tables}\\
\rowcolor{mammoCea!5!white}
CEA targets & \res{off_cea} & \res{CEA} & \res{CEA}\\
CEA items & \res{off_items} & \res{gguf_items} & \res{items}\\
Additional CEA items & --- & \res{gguf_delta_items} & \res{delta_items}\\
CTA targets & \res{off_cta} & \res{CTA} & \res{CTA}\\
\rowcolor{mammoCta!5!white}
CTA classes & \res{off_typed} & \res{gguf_typed} & \res{typed}\\
CPA directions & \res{CPA} & \res{CPA} & \res{CPA}\\
\bottomrule
\end{tabularx}
\end{table}

\paragraph{Choice of examples.}
Running the rule again reproduced all \res{screened} decisions and the records for all \res{candidate_tables} reannotated tables in the archive. Reversing the candidates, the selected examples or both also left every decision unchanged. The rule compares sets and counts distinct examples, so their order within a fixed selection has no effect.

Row order can still affect which examples the rule selects. When we used the last four eligible cells instead of the first four, the rule lost \res{last_lost} answers and gained \res{last_gained} (Table~\ref{tab:context}). Each change involved an abstention. No cell switched from one item to another. Omitting examples also excluded both newly admitted tables, costing another \res{added_existing} assignments.

\begin{table}[!htbp]
\caption{Effect of changing the context for \res{screened} requests. Lost and gained count answers relative to the reference rule. The last three columns show net changes after table selection. CPA labels were unchanged.}
\label{tab:context}
\mammotablayout
\setlength{\tabcolsep}{4pt}
\begin{tabularx}{\linewidth}{Yrrrrrr}
\toprule
\rowcolor{mammoTint}
\tableheading{Intervention} & \tableheading{Answers} & \tableheading{Lost} & \tableheading{Gained} & \tableheading{\(\Delta\) CEA} & \tableheading{\(\Delta\) CTA} & \tableheading{\(\Delta\) tables}\\
\midrule
Last four examples & \res{last_answers} & \res{last_lost} & \res{last_gained} & \res{last_CEA_assigned} & \res{last_CTA_assigned} & \res{last_tables}\\
\rowcolor{mammoCea!5!white}
Omit examples & \res{no_examples_answers} & \res{no_examples_lost} & \res{no_examples_gained} & \res{no_examples_CEA_assigned} & \res{no_examples_CTA_assigned} & \res{no_examples_tables}\\
Omit heading and caption & \res{no_heading_caption_answers} & \res{no_heading_caption_lost} & \res{no_heading_caption_gained} & \res{no_heading_caption_CEA_assigned} & \res{no_heading_caption_CTA_assigned} & \res{no_heading_caption_tables}\\
\bottomrule
\end{tabularx}
\end{table}

Examples can block a match. In the Driver column of \texttt{enwiki-37874858-3}, the heading alone identifies Evgeny Novikov (\qid{Q513702}) as a rally driver. The examples list \emph{auto racing} (\qid{Q5386}) as their sport, whereas Novikov's item lists \emph{rallying} (\qid{Q7856}). The rule abstains because the sport identifiers differ.

\paragraph{Model vetoes.}
Qwen vetoed \res{veto} proposals. Those cells and one column consequently received \unknown{}. Reversing the examples changed \res{order_flips} decisions across sequential calls. With a fresh model instance per call, \res{fresh_changes} of \res{distinct_prompts} distinct prompt pairs differed. Even with the original order, \res{fresh_original_diff} decisions changed between protocols. Model reuse therefore complicates the interpretation of order effects.

\paragraph{Identity checks.}
Without seeing the proposals, reviewers identified the same entity as the rule in all \res{confirmed} cases that Qwen confirmed. Earlier checks during rule development had covered \res{either_accepted} of the \res{rule_assignments} assignments, all in this group.

For \res{aliases} cells referring to footballer Lily Crosthwaite, two Wikidata records matched her name, date of birth and occupation. The CEA file uses \qid{Q105718143} for Crosthwaite. The manifest also accepts \qid{Q141872481} for the same player at these positions only (Section~\ref{sec:scoring}).

Of the \res{veto} proposals that Qwen rejected, \res{veto_novikov} referred to Evgeny Novikov, \res{veto_carr} to Louis Carr and \res{veto_collins} to Debbie Collins. The reviewer found direct support for \res{veto_direct} assignments and contextual support for one (\href{https://github.com/unimib-datAI/mammotab/blob/69fc18e0cd0efd056761150beef7dff714b66e31/paper/anc/veto.tsv}{\nolinkurl{anc/veto.tsv}}). The reviewer saw the proposals, and several cases shared the same context. With only three people represented, it remains unclear how often a veto might prevent an error for other names.

\subsection{Masked links and actual transfers}
On validation pages, the final rule covered \res{test_covered} of \res{test_repeated} eligible repeated mentions. Requiring only donor agreement would have covered \res{test_unanimous_covered}. The final rule matched the item behind the hidden link in \res{test_selected_match} of \res{test_attempts} predictions (\res{test_agreement}, Table~\ref{tab:transfer}).

\begin{table}[!ht]
\caption{Masked predictions and transfers to cells without retained links. Agreement covers predictions only. In each partition the first two rules are alternatives. The final rule combines the next two rows.}
\label{tab:transfer}
\mammotablayout
\setlength{\tabcolsep}{4pt}
\begin{tabularx}{\linewidth}{Yrrrr}
\toprule
\rowcolor{mammoTint}
\tableheading{Linked evidence} & \tableheading{Predictions} & \tableheading{Disagreements} & \tableheading{Agreement} & \tableheading{Transfers}\\
\midrule
\rowcolor{mammoCea!8!white}
\multicolumn{5}{l}{\tableheading[mammoCea]{Development pages}}\\
Item agreement only & \res{dev_unanimous_row}\\
Item and exact title & \res{dev_canonical_row}\\
\addlinespace
Two or more runs & \res{dev_two_canonical_row}\\
One run, personal name & \res{dev_person_row}\\
\textbf{Final rule} & \res{dev_selected_row}\\
\midrule
\rowcolor{mammoCea!8!white}
\multicolumn{5}{l}{\tableheading[mammoCea]{Validation pages}}\\
Item agreement only & \res{test_unanimous_row}\\
Item and exact title & \res{test_canonical_row}\\
\addlinespace
Two or more runs & \res{test_two_canonical_row}\\
One run, personal name & \res{test_person_row}\\
\textbf{Final rule} & \res{test_selected_row}\\
\bottomrule
\end{tabularx}
\end{table}

\paragraph{Why agreement was high.}
Direct lookup of the displayed text reproduced every prediction and every actual transfer on validation pages. For \res{test_canonical_n} predictions (\res{test_canonical_share}), the displayed text exactly matched the title of the hidden link. All these predictions matched the hidden item because both came from the same title lookup. Among the remaining \res{test_other_n} predictions, \res{test_other_match} matched (\res{test_other_agreement}). None of the \res{alias_n} predictions for direct links to a different title matched.

After we excluded the \res{sens_pages} validation pages reviewed during development, \res{sens_miss} of \res{sens_attempts} predictions differed from the hidden item. Agreement still rounded to \res{sens_agreement}.

Direct lookup alone covered \res{display_coverage} of eligible mentions. Among the \res{display_extra} cases where only lookup returned an item, agreement fell to \res{display_extra_agreement}. The single-run rule for personal names accounted for \res{test_person_predictions} of masked predictions and \res{test_person_transfers} of actual transfers. Agreement on masked links therefore cannot establish accuracy on recipients.

\paragraph{Corroboration in other tables.}
Of \res{test_selected_fills} actual validation transfers, \res{same_header_witnessed} had a counterpart under the same heading elsewhere on the page. All counterparts agreed for \res{same_header_all_agree} recipients. Dropping the heading requirement increased the number with counterparts to \res{text_only_witnessed}.

After removing links that repeated the donor's title lookup, only \res{other_witnesses} recipients (\res{other_share}) had a same-heading comparison. The \res{other_agree} agreements involved redirects. The \res{other_disagree} disagreements involved other titles and often shared a single source. For example, \res{strike_us} transfers of \emph{United States} (\qid{Q30}) were compared with one cell linking that text to the United States Navy (\qid{Q11220}) in \texttt{enwiki-146895-6}.

\subsection{Coverage and corrections}
\paragraph{Cells.}
Transfers supplied \res{selected_fills} item assignments across \res{tables_with_fills} tables, covering \res{fills_pct} of CEA targets that lacked both a retained link and an item after review. Of the \res{unknown} cells still marked \unknown{}, \res{unknown_unlinked_pct} had no retained link.

\paragraph{Columns.}
CTA assigned a class to \res{typed_pct} of columns. Among these, \res{direct_none} had no direct match for the selected class and \res{direct_below} had some matches but fell below the threshold. Ignoring types copied during transfer put another \res{threshold_with_copies_only} columns below it. The phase check withheld \res{phase} season labels from columns listing competition stages.

\paragraph{Directed pairs.}
Initial checks removed \res{removed_cpa} directions and final corrections removed a further \res{corr_removed}. The released \res{CPA} assignments covered \res{unordered} unordered column pairs. Of \res{bidirectional} pairs annotated in both directions, \res{different_pct} carried different properties in each direction. For \res{two_pairs_pct} of assignments, exactly two distinct pairs were eligible.

\begingroup
\renewcommand{\floatpagefraction}{0.75}
\subsection{How filtering changes the benchmark}
\label{sec:shift}

Stricter filters change which labels a benchmark can test (Table~\ref{tab:shift}). The original vocabulary includes \res{single_classes} classes and \res{single_properties} properties that occur only once.

\begin{table}[!ht]
\caption{Assignments and distinct labels retained under each filter. Top ten is the share of retained assignments with one of the ten most frequent original labels. TV measures distance from the unfiltered distribution.}
\label{tab:shift}
\mammotablayout
\setlength{\tabcolsep}{5pt}
\begin{tabularx}{\linewidth}{Yrrrrr}
\toprule
\rowcolor{mammoTint}
\tableheading{Selection rule} & \tableheading{Records} & \tableheading{Retained} & \tableheading{Labels} & \tableheading{Top ten} & \tableheading{TV}\\
\midrule
\rowcolor{mammoCta!8!white}
\multicolumn{6}{l}{\tableheading[mammoCta]{Column types (CTA)}}\\
All assigned & \res{cta_all_row}\\
At least one direct match & \res{cta_any_row}\\
$D_j\geq\tau(n)$ & \res{cta_threshold_row}\\
$D_j=1$ & \res{cta_full_row}\\
\midrule
\rowcolor{mammoCpa!8!white}
\multicolumn{6}{l}{\tableheading[mammoCpa]{Directed properties (CPA)}}\\
All assigned & \res{cpa_all_row}\\
$R_{jk}\geq 1/4$ & \res{cpa_quarter_row}\\
$R_{jk}\geq 1/2$ & \res{cpa_half_row}\\
$R_{jk}\geq 1/2$ and $m_{jk}\geq 5$ & \res{cpa_half_five_row}\\
$R_{jk}=1$ & \res{cpa_full_row}\\
\bottomrule
\end{tabularx}
\end{table}

Requiring direct matches in enough rows to meet the CTA threshold removes \res{lost_classes} classes (\res{cta_vocab_loss}). Only \res{cta_lost_singletons} occurred once. For example, \emph{audiovisual work} (\qid{Q2431196}) labeled \res{audiovisual_all} columns. Only \res{audiovisual_any} had a direct match and none reached the threshold. The most frequent class, \emph{human} (\qid{Q5}), retained \res{Q5_kept} of \res{Q5} assignments (\res{Q5_pct}).

Requiring eligible pairs in at least half the rows removes \res{lost_properties} properties (\res{cpa_vocab_loss}), including \res{cpa_lost_singletons} that occurred once. The two filters eliminate \res{cta_record_ratio} and \res{cpa_record_ratio} times as many labels, respectively, as expected from random sampling of assignments (Table~\ref{tab:sampling}). Losses also exceeded expectations under page sampling. The missing classes and properties accounted for only \res{cta_lost_mass_pct} and \res{cpa_lost_mass_pct} of the original CTA and CPA assignments, respectively.

\begin{table}[!htbp]
\caption{Distinct labels lost to filtering compared with random sampling of assignments or pages. Each control matches the expected number of retained assignments for its task.}
\label{tab:sampling}
\mammotablayout
\begin{tabularx}{\linewidth}{Yrrrr}
\toprule
\rowcolor{mammoTint}
\tableheading{Filter} & \tableheading{Discard rate} & \tableheading{Observed} & \tableheading{By record} & \tableheading{By page}\\
\midrule
\rowcolor{mammoCta!5!white}
CTA, $D_j\geq\tau(n)$ & \res{cta_discarded_pct} & \res{lost_classes} & \res{cta_record_loss} & \res{cta_page_loss}\\
\rowcolor{mammoCpa!5!white}
CPA, $R_{jk}\geq 1/2$ & \res{cpa_discarded_pct} & \res{lost_properties} & \res{cpa_record_loss} & \res{cpa_page_loss}\\
\bottomrule
\end{tabularx}
\end{table}

Requiring eligible pairs in every row retains just \res{P175_kept} of \res{P175} assignments for \emph{performer} (\pid{P175}, \res{P175_pct}) and \res{P54_kept} of \res{P54} for \emph{member of sports team} (\pid{P54}, \res{P54_pct}) (Figure~\ref{fig:retention}).

\begin{figure}[!htbp]
\centering
\begin{tikzpicture}[
    x=2.35pt, y=18pt, font=\small\sffamily,
    retention all/.style={fill=mammoCpa},
    retention half/.style={fill=white,draw=mammoCpa,line width=1.15pt}
  ]
  \foreach \row in {2,4,6,8,10} {
    \fill[mammoCpa!4!white] (-93,{\row-0.5}) rectangle (100,{\row+0.5});
  }
  \foreach \tick in {0,25,50,75,100}{
    \draw[mammoLine!70!white] (\tick,0.5) -- (\tick,10.5);
    \node[anchor=north,font=\footnotesize\sffamily] at (\tick,0.45) {\tick\%};
  }
  \node[anchor=west,font=\small\sffamily\bfseries,text=mammoInk] at (-91,11.3) {Property};
  \node[anchor=east,font=\small\sffamily\bfseries,text=mammoInk] at (-6,11.3) {Total};
  \node[font=\small\sffamily\bfseries,text=mammoInk] at (50,11.3) {Assignments retained};
  \foreach \y/\id/\term in {
    10/P175/Performer,9/P54/Sports team,8/P361/Part of,7/P3450/Sports season,
    6/P131/Administrative area,5/P102/Political party,4/P118/League,
    3/P5138/Team season,2/P57/Director,1/P17/Country}{
    \node[anchor=west,font=\footnotesize\ttfamily,text=mammoCpa] at (-91,\y) {\id};
    \node[anchor=west] at (-75,\y) {\term};
    \node[anchor=east] at (-6,\y) {\res{\id_total}};
    \edef\lo{\csname mt@\id_full\endcsname}
    \edef\hi{\csname mt@\id_half\endcsname}
    \draw[mammoCpa!44!white,line width=1.6pt] (\lo,\y) -- (\hi,\y);
    \fill[retention all] (\lo,\y) circle[radius=2.7pt];
    \draw[retention half] (\hi,\y) ++(-2.8pt,-2.8pt) rectangle ++(5.6pt,5.6pt);
  }
  \fill[retention all] (-59,-1.1) circle[radius=2.7pt];
  \node[anchor=west] at (-56,-1.1) {All rows eligible};
  \draw[retention half] (0,-1.1) ++(-2.8pt,-2.8pt) rectangle ++(5.6pt,5.6pt);
  \node[anchor=west] at (3,-1.1) {At least half of rows eligible};
\end{tikzpicture}
\caption{Retention for the ten most frequent properties, ranked by the original assignment counts shown at left.}
\label{fig:retention}
\end{figure}
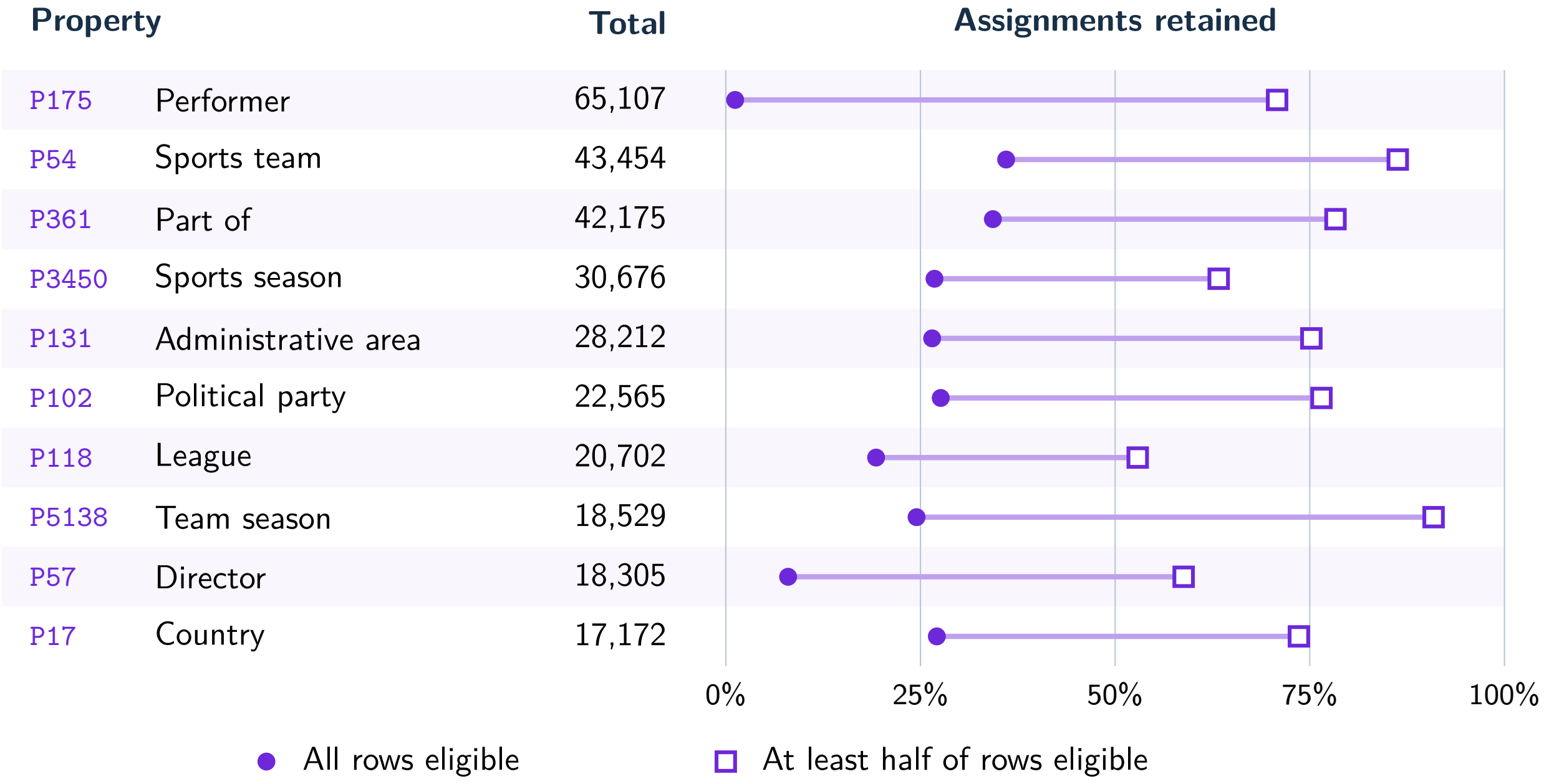

\subsection{When evidence and column meaning diverge}
\label{sec:roles}

The four checks for mismatched column roles flagged \res{role_flags} assignments in \res{role_tables} tables on \res{role_pages} pages. All \res{phase_flags} flagged season labels met the CTA threshold. Of the \res{phase_full} with direct support in every row, \res{phase_one} repeated a single item. In \texttt{enwiki-11632002-10}, \emph{Round 1} through \emph{Round 4} all link to one FA Cup article (\qid{Q925056}) and receive its season label (\qid{Q27020041}).

For \res{prop_full_votes} flagged property assignments, every row was eligible and every distinct pair supported the property (Table~\ref{tab:roles}). The flags identify cases for inspection and cannot establish an error rate.

\begin{table}[!htbp]
\caption{Flagged properties by direction. The final column requires eligible pairs in every row and support for the property from every distinct pair.}
\label{tab:roles}
\mammotablayout
\setlength{\tabcolsep}{4pt}
\begin{tabularx}{\linewidth}{Yrrrr}
\toprule
\rowcolor{mammoTint}
\tableheading{Role under review} & \tableheading{Flagged} & \tableheading{$R\geq 1/2$} & \tableheading{$R=1$} & \tableheading{Full and unanimous}\\
\midrule
Capital & \res{flag_capital_row}\\
Citizenship & \res{flag_citizen_row}\\
Match venue & \res{flag_venue_row}\\
\midrule
Total & \res{prop_flags} & \res{prop_half} & \res{prop_full} & \res{prop_full_votes}\\
\bottomrule
\end{tabularx}
\end{table}

In \texttt{enwiki-375986-1}, the largest city is also the capital (\pid{P36}) in 19 of 28 rows. Assam illustrates the risk of applying the majority relation to the whole column. Its capital is Dispur and its largest city is Guwahati. In \texttt{enwiki-10257-6}, only five of eight distinct opponent--venue pairs match the opponent's home ground (\pid{P115}).

Removing all flagged assignments left vocabulary sizes unchanged before and after filtering.

\begin{samepage}
When we excluded pairs that relied on \texttt{country\_topic}, \res{topic_count} assignments of \emph{country} (\pid{P17}) fell below the minimum of two distinct pairs. In \texttt{enwiki-11252571-1}, for example, the \pid{P17} statement for \emph{Wind power in Sweden} helped the resolver identify Sweden. A separate \pid{P17} statement linking Markbygden Wind Farm to Sweden then supplied a vote for the relation between the columns.\par
\end{samepage}

\subsection{Semantic compatibility after correction}
\label{sec:semantic-results}

In the sample of \res{sem_n} positions, the AI-assisted review found \res{sem_compatible} compatible, \res{sem_incompatible} incompatible and \res{sem_uncertain} uncertain assignments (Table~\ref{tab:semantic}). One remained unassessed. We interpret the counts within each group because the sampling units differed and some transfers came from the same page. Section~\ref{sec:manual-evaluation} outlines a separate sampling design for estimating accuracy across the corpus.

\begin{table}[!htbp]
\caption{AI judgments on the separate sample of \res{sem_pages} pages. Uncertain cases include plausible differences in specificity.}
\label{tab:semantic}
\mammotablayout
\setlength{\tabcolsep}{4pt}
\begin{tabularx}{\linewidth}{Yrrrrr}
\toprule
\rowcolor{mammoTint}
\tableheading{Sampling unit} & \tableheading{Cases} & \tableheading{Compatible} & \tableheading{Incompatible} & \tableheading{Uncertain} & \tableheading{Unassessed}\\
\midrule
\rowcolor{mammoCea!5!white}
CEA transfer & \res{sem_R_row}\\
CEA direct title & \res{sem_D_row}\\
\rowcolor{mammoCta!5!white}
CTA class & \res{sem_T_row}\\
CPA direction & \res{sem_P_row}\\
\bottomrule
\end{tabularx}
\end{table}

\paragraph{How errors propagate.}
All \res{sem_donors} transfers matched their donors. Both initial readings agreed with the released item in \res{sem_transfer_agreement} cases. One discrepancy concerned how precisely to identify \emph{Prussia} in 1760. In the other case, the transfer copied the donor's historical error. A 1980 entry for SNK identified a \href{https://www.snk-corp.co.jp/us/company/}{company founded in 2001} (\qid{Q1044563}). We treated the \href{https://www.snk-corp.co.jp/snk-history/history/}{earlier company} (\qid{Q1073880}) as legally distinct.

In a \href{https://en.wikipedia.org/w/index.php?oldid=1382971935}{wine production table}, \res{sem_wine} of \res{sem_wine_rows} rows linked a country name to something other than the country. For example, \emph{Japan} linked to Japanese wine. These links helped support the class \emph{aspect in a geographic region} (\qid{Q74817647}), with \res{sem_wine_support} direct matches. In an \href{https://en.wikipedia.org/w/index.php?oldid=1376808923}{election table}, two of three outgoing members won reelection. Their rows supplied a majority for linking outgoing members to the incoming members' parties (\pid{P102}), even though the parties differed in the third row.

\paragraph{Targeted review.}
All \res{sem_roles} previously flagged directions passed the majority test. After counting each pair once per direction, \res{sem_votes} of \res{sem_pairs} pairs supported the assigned property. The two readings agreed on \res{sem_role_agreement} cases. After reconciliation, \res{sem_role_incompatible} directions across \res{sem_incompatible_tables} tables conflicted with the column roles. Of the rest, \res{sem_role_uninformative} were uninformative, \res{sem_role_ambiguous} ambiguous and \res{sem_role_defensible} defensible.

For the \res{sem_self_directions} flagged directions labeled \emph{country} (\pid{P17}), each of the \res{sem_self_pairs} eligible pairs contained the same Wikidata item in both columns. Reversing the columns therefore left the vote count unchanged. In these cases, distinguishing the two directions would require additional context.

Targeted checks found \res{sem_identity} incompatible assignments, including \res{sem_wine} country cases and \res{sem_disputed} disputed namesakes. Another \res{sem_temporal} entries predated the current SNK company. We checked dates and credits without independently verifying each manufacturer. These \res{sem_priority} positions clustered on just \res{sem_priority_pages} pages and included all three CEA mismatches in Table~\ref{tab:semantic}.

\subsection{Execution time}
\label{sec:time}
\noindent\begin{minipage}{\linewidth}
We processed \res{input_gb}\,GB of compressed data on a 10-core Apple M4 Mac with 16\,GiB of unified memory (Table~\ref{tab:timing}). Wikipedia download and Wikidata indexing overlapped. Both incremental stages reused the index without a language model. The correction pass used \res{corr_workers} workers.\par\medskip
\captionof{table}{Elapsed time by stage. The initial build started in an empty directory. Input sizes use decimal gigabytes. The time for the column rule includes \res{export_time} for export, graph checks and the archive checksum, plus gaps between steps.}
\label{tab:timing}
\mammotablayout
\begin{tabularx}{\linewidth}{L{.23\linewidth}Yr}
\toprule
\rowcolor{mammoTint}
\tableheading{Stage} & \tableheading{Measured interval} & \tableheading{Elapsed time}\\
\midrule
Initial build & Input acquisition through indexing, extraction and annotation to the \res{checkpoint}-table checkpoint & \res{initial_time}\\
\addlinespace
\rowcolor{mammoCea!5!white}
Column rule & Candidate selection through reconsideration of exclusions, annotation, export and ZIP checksum & \res{rules_time}\\
\addlinespace
Correction pass & Read the annotated checkpoint, apply corrections, recompute properties and write the final ZIP & \res{corr_seconds}~s\\
\addlinespace
\rowcolor{mammoCea!5!white}
Verification & Compare the corrected archive with its input and verify the changes to the task files & \res{verify_seconds}~s\\
\bottomrule
\end{tabularx}
\end{minipage}\par\medskip

We timed each stage separately. Input verification and part of a repeatability check overlapped with export. The intervals exclude rule changes, quality review and subsequent analyses. A total runtime would require a continuous measurement from the initial download through the final export. Comparing the two resolvers would also require runs under matched conditions.

\endgroup
\section{Diagnosing annotation errors with MammoTab}
\label{sec:diagnostics}

MammoTab~25 identified ten challenges in semantic table interpretation \citep[Sec.~3 and Table~2]{Cremaschi2026MammoTab25}. Table~\ref{tab:diagnostics} connects each challenge to the evidence available in MammoTab~2026 and to a test that an evaluator could carry out. The resolution status identifies cells resolved by column evidence, while direct types identify explicit class matches and pair eligibility identifies potential property voters. These distinctions allow an evaluator to separate a failure to resolve a name from a failure to interpret its role.

\begin{table}[!ht]
\caption{Evidence and proposed diagnostic checks for the ten MammoTab~25 challenges. The order follows the original comparison \citep[Table~2]{Cremaschi2026MammoTab25}.}
\label{tab:diagnostics}
\mammotablayout
\begin{tabularx}{\linewidth}{L{0.22\linewidth}YY}
\toprule
\rowcolor{mammoTint}
\tableheading{Challenge} & \tableheading{Available evidence} & \tableheading{Proposed check}\\
\midrule
\tableheading{1. Column roles} & The JSON distinguishes named-entity and literal columns and records literal types. & Compare results by role and literal type. Evaluate the selected CTA class separately.\\
\addlinespace
\tableheading{2. Domain heterogeneity} & At generation time, the \texttt{single\_domain} flag indicates at most two columns with a selected class. & Use the flag to select cases, then identify the domains from headers and values.\\
\addlinespace
\tableheading{3. Content diversity} & The table statistics distinguish matches to frequent Wikidata types from other type matches. & Sample by these counts and assess how general or specialized the content is.\\
\addlinespace
\tableheading{4. Limited context} & The archive retains available headers and captions. The pipeline can also extract surrounding article text. & Group cases by available context and report exactly what each system receives.\\
\addlinespace
\tableheading{5. Matching values to the graph} & The local index stores names and aliases. Dedicated runs can introduce lexical and numeric variants. & Compare the effects of aliases, acronyms, typos and numeric deviations separately.\\
\addlinespace
\rowcolor{mammoCea!5!white}
\tableheading[mammoCea]{6. Entity disambiguation} & The record preserves retained links and resolution statuses, including redirects and section-based decisions. & Compare cases by status and adjudicate referents for homonyms.\\
\rowcolor{mammoCea!5!white}
\tableheading[mammoCea]{7. \nil{} detection} & \nil{} records an absent eligible Wikipedia title. Conflicting titles remain unresolved. & Verify title absence separately from the existence of an acceptable Wikidata item.\\
\rowcolor{mammoCta!5!white}
\tableheading[mammoCta]{8. Semantic class selection} & The generator uses the class hierarchy, coverage thresholds and evidence about column roles. & Check class specificity and whether abstentions are justified.\\
\rowcolor{mammoCpa!5!white}
\tableheading[mammoCpa]{9. Property selection} & The stored items and resolution statuses identify which ordered pairs are eligible. Recomputing votes requires the graph. & Check the intended property, direction and row coverage. Include cases with plausible properties at different levels of specificity.\\
\addlinespace
\tableheading{10. Table size and shape} & The table matrices give the number of body rows and columns. & Compare size and shape strata using the same inputs and evaluation criteria.\\
\bottomrule
\end{tabularx}
\end{table}

\subsection{Proposed protocol for independent manual evaluation}
\label{sec:manual-evaluation}

For a prospective test, reserve new pages before rule development. Keep all tables from a page together and check for duplicate bodies across partitions. For an estimate over the current archive, draw a probability sample of pages and targets with known inclusion probabilities. Stratify by decision type, including abstentions, and by evidence coverage. Sample actual transfer recipients separately from linked cells. The \res{alias_n} masked links to different titles are useful retrospective diagnostics. They belong outside the sample of actual transfers.

Report the number of pages, tables and targets in each stratum. Weight estimates by the inverse selection probabilities and use uncertainty intervals that account for clustering by page. For example, resample pages within sampling strata, keeping all sampled targets from a page together.

For a separate validation exercise, we drew a stratified sample of \res{sample_cases} recipients on \res{sample_pages} distinct validation pages. We crossed the two rule branches with presence or absence of a counterpart under the same heading. Within each stratum we selected 50 pages by a seeded hash ranking, then one recipient per selected page by a separate ranking. Pages could enter more than one stratum. For $P_s$ pages in stratum $s$ and $n_{ps}$ recipients on page $p$ in that stratum, the sampling weight is $P_s n_{ps}/50$.

After the final corrections, the sampled cells retained their original coordinates and Wikidata identifiers. We recalculated the sampling weights and updated the context shown to reviewers. Both review files omit the generated labels. The supplement provides the sampling code, stratum counts and a checksum of the selected coordinates. This validation sample shares no pages with the sample in Table~\ref{tab:semantic}. The proposed human review would complement the earlier AI assessment of these cases.

For each task under study, use the page ID to retrieve the article from the frozen Wikipedia dump and record its revision ID. Ask two human reviewers to judge the cell referent, acceptable classes and directed properties independently using that revision and the matching graph snapshot. Withhold the generator's labels and Codex judgments until each reviewer has recorded the evidence, acceptable alternatives and unresolved cases. Report agreement before reconciliation, retain both judgments and document each adjudication. Only then compare the adjudicated labels with the generated assignments.

\subsection{Proposed benchmark inputs and scoring}
\label{sec:scoring}

A table-only benchmark supplies body cells, available headers and captions, and the task coordinates under opaque table identifiers. The evaluator retains links, resolution statuses and reference labels. Report settings that also disclose source links or article context separately. Compare systems on the same inputs, cases and snapshots, and keep all tables from one article together. For tests of generalization to unseen table bodies, group pages linked by identical CSVs before splitting.

\paragraph{Scoring the released CEA file.}
Use the table identifier and zero-based body coordinates in the manifest's \texttt{cea\_equivalences} list. Normalize identifiers to the reference IRI format. At a listed position, map the accepted alternative to the canonical identifier before exact comparison. Keep one prediction and one reference per position. Applying this substitution at all \res{aliases} positions and normalizing the resulting stream reproduced the original CEA digest. A scorer that reads only the reference CSV misses these exceptions. A global merge would extend the decision beyond the reviewed evidence.

\paragraph{Cell entities and absent titles in a human evaluation.}
Score a predicted item against the referents accepted by reviewers. Accept a prediction of no matching item when reviewers establish that the graph snapshot contains no matching item. Verify a \nil{} title by checking the normalized authored destination against the frozen Wikipedia title catalog. Evaluate title existence under a separately reported input setting if the system receives the destination. An absent Wikipedia title can coexist with a valid Wikidata referent.

\paragraph{Column types and directed properties.}
Compare CTA predictions with accepted classes. Report exact matches first and any hierarchical partial credit separately under a prespecified rule. For CPA, check whether reviewers accept the property in the specified direction. Agreement at the released coordinates measures the ability to reproduce the generator's assignments. Relation discovery also requires independently adjudicated candidate directions beyond the supplied CPA targets, including directions with no applicable property.

\paragraph{Abstentions and denominators.}
Include generator abstentions when reviewers establish an outcome. Let $N$ be the number of adjudicated targets, $A$ the number answered by a system and $C$ the number of accepted answers. Report coverage $A/N$, overall accuracy $C/N$ and accuracy conditional on answering $C/A$ when $A>0$. An explicit, adjudicated absence counts as an answer. System abstentions stay in $N$. For unequal sampling probabilities replace each count in the ratios by the sum of the corresponding sampling weights. Report unresolved cases separately, including their weighted share of the sample.

\subsection{Scope and interpretation of the results}
\label{sec:limitations}

\paragraph{What link masking measures.}
Masking tests whether the rule recovers the linked item. In \res{test_canonical_n} of \res{test_attempts} comparisons, the prediction and reference came from the same title lookup. The other cases reveal what a link can convey beyond the visible name.

The original markup can help distinguish mentions that editors left unlinked from links lost during extraction. We propose estimating transfer accuracy by reviewing a sample of actual recipients (Section~\ref{sec:manual-evaluation}).

\paragraph{Repeated inputs.}
We found \res{dup_tables} tables in \res{dup_groups} groups of identical CSVs. Of these groups, \res{dup_cross} span both partitions and \res{dup_variant} differ in at least one task. A group can meet both conditions. Headings and page context can explain different annotations. To test generalization to unseen table bodies, keep pages with identical bodies in the same partition.

\paragraph{Choosing an evaluation population.}
Matching \unknown{} reproduces the exporter's decision to abstain. Independent review of a sample, including cells with no visible mention, could establish when abstention is appropriate. Reviewers can check for a Wikipedia title and a matching Wikidata item separately.

Filters based on direct matches, eligible rows or distinct pairs select different subsets. An inherited class can fit a column with no direct matches, and an eligible pair may supply no vote for a property. Reporting the target count and vocabulary of each subset helps readers separate changes in the evaluation population from changes in performance.

\paragraph{Inspection flags.}
Of \res{tables} tables, \res{clear_tables} passed without a flag, \res{review_only} had only lower-priority findings and \res{warn_tables} received at least one warning. The \res{flag_total} warnings comprise \res{flag_header_row} header repetitions in the body, \res{flag_unparsed} possible encoding artifacts and \res{flag_repeat_opposed} transferred mentions contradicted by all comparable links under the same heading elsewhere on the page. A table can trigger several warnings. These flags identify cases to inspect without deciding which reading is correct.

\paragraph{Rebuilding from XML.}
The final pass preserved the checkpoint coordinates when restoring section headings. We compared this procedure with recovering sections before filtering in the current extractor, before any new entity annotation. Of \res{xml_compared} tables with year or party corrections, \res{xml_matched} had identical structure. In the other \res{xml_changed}, removing year separators first caused the filter to drop \res{xml_constant} constant columns and \res{xml_sparse} columns with more than half their cells empty. The checkpoint retains these \res{xml_columns} columns and their \res{xml_items} item assignments. Reproducing the release therefore requires the recorded checkpoint and filter order.

\paragraph{Scope.}
The selected English Wikipedia tables contain several links in at least one column, making them useful for studying how evidence accumulates within a column. Estimating recall across Wikipedia would also require sampling excluded tables. Extending the analysis to other languages would involve adapting and testing rules based on English headings and templates. Missing titles and time-dependent relations may reflect changes during the 22 days between snapshots.

\section{Conclusion}
\label{sec:conclusion}
MammoTab 2026 records how the generator linked \res{items} cells to Wikidata across \res{tables} English Wikipedia tables. When we masked links on validation pages, \res{test_agreement} of the rule's predictions matched the hidden item. The records help explain this agreement. Direct title lookup reproduced every prediction, and most hidden links pointed to that same title.

For actual transfers, we looked for the same mention under the same heading in another table on the page. After excluding links that repeated the donor's title, \res{other_witnesses} of \res{test_selected_fills} transfers allowed this comparison. The source rows also provided useful context. In the SNK example, the year helped distinguish two companies that shared a name.

The column rule resolved \res{rule_assignments} ambiguous mentions and brought \res{admissions} more tables into the archive, adding \res{delta_items} item assignments over the baseline. Varying the examples changed some decisions, while reversing the same examples left all decisions unchanged. The rule alone assigned \res{veto} more items and one more column class than the Qwen control. Those \res{veto} cases involved three people, and the reviewer saw the proposals. A broader review with proposals hidden could compare the accuracy of the two approaches.

The direct type threshold reduced the number of CTA assignments by \res{cta_discarded_pct}. Requiring eligible pairs in at least half the rows reduced CPA assignments by \res{cpa_discarded_pct}. Each filter removed more than twice as many distinct labels as expected under either sampling control. Reporting the vocabulary retained alongside coverage makes this effect visible when comparing benchmarks.

Column context complements graph evidence. All \res{sem_roles} previously flagged directions met the majority threshold. In \res{sem_role_incompatible} of these cases, the AI-assisted review found that the property conflicted with the roles of the columns.

The Falkirk fixtures in the introduction show the value of reading rows together. The same opponent played at two different venues, and the generator left the relation between these columns unassigned. By keeping the rows and links alongside the annotations, MammoTab lets researchers examine such decisions, test alternative rules and select cases for independent human review.

\section*{Data and code availability}
\noindent\textbf{GitHub}\quad \href{https://github.com/unimib-datAI/mammotab/tree/69fc18e0cd0efd056761150beef7dff714b66e31}{\nolinkurl{https://github.com/unimib-datAI/mammotab}}\quad \href{https://github.com/unimib-datAI/mammotab/tree/69fc18e0cd0efd056761150beef7dff714b66e31/paper/anc}{Supplement (\texttt{paper/anc})}\par
\noindent\textbf{Zenodo}\quad \url{https://doi.org/10.5281/zenodo.25390886}

\section*{Declarations}
Marco Cremaschi is the sole author. No funding was received for this study. The author declares no competing interests. The study analyzes public Wikipedia and Wikidata content.

OpenAI Codex assisted with implementation, automated checks, contextual review, data analysis and manuscript preparation.

\begingroup
\raggedright
\interlinepenalty=10000

\endgroup

\begin{thebibliography}{27}
\providecommand{\natexlab}[1]{#1}
\providecommand{\url}[1]{\texttt{#1}}
\expandafter\ifx\csname urlstyle\endcsname\relax
  \providecommand{\doi}[1]{doi: #1}\else
  \providecommand{\doi}{doi: \begingroup \urlstyle{rm}\Url}\fi

\bibitem[Abdelmageed et~al.(2022)Abdelmageed, Schindler, and
  K{\"o}nig-Ries]{Abdelmageed2022BiodivTabDataset}
Nora Abdelmageed, Sirko Schindler, and Birgitta K{\"o}nig-Ries.
\newblock fusion-jena/{BiodivTab}.
\newblock Zenodo, dataset, version {SemTab2022}, 2022.
\newblock URL \url{https://doi.org/10.5281/zenodo.7319654}.

\bibitem[Abdelmageed et~al.(2023{\natexlab{a}})Abdelmageed, Chen, Cutrona,
  Efthymiou, Hassanzadeh, Hulsebos, Jim{\'e}nez-Ruiz, Sequeda, and
  Srinivas]{Abdelmageed2023SemTab22}
Nora Abdelmageed, Jiaoyan Chen, Vincenzo Cutrona, Vasilis Efthymiou, Oktie
  Hassanzadeh, Madelon Hulsebos, Ernesto Jim{\'e}nez-Ruiz, Juan Sequeda, and
  Kavitha Srinivas.
\newblock Results of {SemTab} 2022.
\newblock In \emph{Proceedings of the Semantic Web Challenge on Tabular Data to
  Knowledge Graph Matching ({SemTab} 2022)}, volume 3320 of \emph{CEUR Workshop
  Proceedings}, pages 1--13, 2023{\natexlab{a}}.
\newblock URL \url{https://ceur-ws.org/Vol-3320/paper0.pdf}.

\bibitem[Abdelmageed et~al.(2023{\natexlab{b}})Abdelmageed, Schindler, and
  K{\"o}nig-Ries]{Abdelmageed2023BiodivTab}
Nora Abdelmageed, Sirko Schindler, and Birgitta K{\"o}nig-Ries.
\newblock {BiodivTab}: Semantic table annotation benchmark construction,
  analysis, and new additions.
\newblock In \emph{Proceedings of the 17th International Workshop on Ontology
  Matching}, volume 3324 of \emph{CEUR Workshop Proceedings}, pages 37--48,
  2023{\natexlab{b}}.
\newblock URL \url{https://ceur-ws.org/Vol-3324/om2022_LTpaper4.pdf}.

\bibitem[Avogadro et~al.(2023)Avogadro, Cremaschi, D'Adda, {De Paoli}, and
  Palmonari]{Avogadro2023LamAPI}
Roberto Avogadro, Marco Cremaschi, Fabio D'Adda, Flavio {De Paoli}, and Matteo
  Palmonari.
\newblock {LamAPI}: A comprehensive tool for string-based entity retrieval with
  type-base filters.
\newblock In \emph{Proceedings of the 17th International Workshop on Ontology
  Matching}, volume 3324 of \emph{CEUR Workshop Proceedings}, pages 25--36,
  2023.
\newblock URL \url{https://ceur-ws.org/Vol-3324/om2022_LTpaper3.pdf}.

\bibitem[Bhagavatula et~al.(2015)Bhagavatula, Noraset, and
  Downey]{Bhagavatula2015TabEL}
Chandra~Sekhar Bhagavatula, Thanapon Noraset, and Doug Downey.
\newblock {TabEL}: Entity linking in web tables.
\newblock In \emph{The Semantic Web -- {ISWC} 2015}, volume 9366 of
  \emph{Lecture Notes in Computer Science}, pages 425--441. Springer, 2015.
\newblock \doi{10.1007/978-3-319-25007-6_25}.

\bibitem[Cremaschi et~al.(2025)Cremaschi, Belotti, D'Souza, and
  Palmonari]{Cremaschi2025MammoTab25Dataset}
Marco Cremaschi, Federico Belotti, Jennifer D'Souza, and Matteo Palmonari.
\newblock {MammoTab} 25: A large-scale dataset for semantic table
  interpretation -- training, testing, and detecting weaknesses.
\newblock Zenodo, dataset, version 1, 2025.
\newblock URL \url{https://doi.org/10.5281/zenodo.16562700}.

\bibitem[Cremaschi et~al.(2026)Cremaschi, Belotti, D'Souza, and
  Palmonari]{Cremaschi2026MammoTab25}
Marco Cremaschi, Federico Belotti, Jennifer D'Souza, and Matteo Palmonari.
\newblock {MammoTab} 25: A large-scale dataset for semantic table
  interpretation -- training, testing, and detecting weaknesses.
\newblock In \emph{The Semantic Web -- {ISWC} 2025}, volume 16141 of
  \emph{Lecture Notes in Computer Science}, pages 131--148. Springer, 2026.
\newblock \doi{10.1007/978-3-032-09530-5_8}.

\bibitem[Cutrona et~al.(2020)Cutrona, Bianchi, Jim{\'e}nez-Ruiz, and
  Palmonari]{Cutrona2020ToughTables}
Vincenzo Cutrona, Federico Bianchi, Ernesto Jim{\'e}nez-Ruiz, and Matteo
  Palmonari.
\newblock {Tough Tables}: Carefully evaluating entity linking for tabular data.
\newblock In \emph{The Semantic Web -- {ISWC} 2020}, volume 12507 of
  \emph{Lecture Notes in Computer Science}, pages 328--343. Springer, 2020.
\newblock \doi{10.1007/978-3-030-62466-8_21}.

\bibitem[Deng et~al.(2021)Deng, Sun, Lees, Wu, and Yu]{Deng2021TURL}
Xiang Deng, Huan Sun, Alyssa Lees, You Wu, and Cong Yu.
\newblock {TURL}: Table understanding through representation learning.
\newblock \emph{Proceedings of the VLDB Endowment}, 14\penalty0 (3):\penalty0
  307--319, 2021.
\newblock \doi{10.14778/3430915.3430921}.

\bibitem[Efthymiou et~al.(2017)Efthymiou, Hassanzadeh, Rodriguez-Muro, and
  Christophides]{Efthymiou2017WikiGS}
Vasilis Efthymiou, Oktie Hassanzadeh, Mariano Rodriguez-Muro, and Vassilis
  Christophides.
\newblock Matching web tables with knowledge base entities: From entity lookups
  to entity embeddings.
\newblock In \emph{The Semantic Web -- {ISWC} 2017}, volume 10587 of
  \emph{Lecture Notes in Computer Science}, pages 260--277. Springer, 2017.
\newblock \doi{10.1007/978-3-319-68288-4_16}.

\bibitem[Hassanzadeh et~al.(2023)Hassanzadeh, Abdelmageed, Efthymiou, Chen,
  Cutrona, Hulsebos, Jim{\'e}nez-Ruiz, Khatiwada, Korini, Kruit, Sequeda, and
  Srinivas]{Hassanzadeh2023SemTab}
Oktie Hassanzadeh, Nora Abdelmageed, Vasilis Efthymiou, Jiaoyan Chen, Vincenzo
  Cutrona, Madelon Hulsebos, Ernesto Jim{\'e}nez-Ruiz, Aamod Khatiwada, Keti
  Korini, Benno Kruit, Juan Sequeda, and Kavitha Srinivas.
\newblock Results of {SemTab} 2023.
\newblock In \emph{Proceedings of the Semantic Web Challenge on Tabular Data to
  Knowledge Graph Matching ({SemTab} 2023)}, volume 3557 of \emph{CEUR Workshop
  Proceedings}, pages 1--14, 2023.
\newblock URL \url{https://ceur-ws.org/Vol-3557/paper0.pdf}.

\bibitem[Hassanzadeh et~al.(2025)Hassanzadeh, Cremaschi, D'Adda, Azanzi, Bikim,
  and Jim{\'e}nez-Ruiz]{Hassanzadeh2025SemTab}
Oktie Hassanzadeh, Marco Cremaschi, Fabio D'Adda, Fidel~Jiomekong Azanzi,
  Jean~Petit Bikim, and Ernesto Jim{\'e}nez-Ruiz.
\newblock Results of {SemTab} 2025.
\newblock In \emph{Proceedings of the 20th International Workshop on Ontology
  Matching}, volume 4144 of \emph{CEUR Workshop Proceedings}, pages 216--220,
  2025.
\newblock URL \url{https://ceur-ws.org/Vol-4144/om2025-SemTab-paper0.pdf}.

\bibitem[Hulsebos et~al.(2023)Hulsebos, Demiralp, and
  Groth]{Hulsebos2023GitTables}
Madelon Hulsebos, {\c{C}}a{\u{g}}atay Demiralp, and Paul Groth.
\newblock {GitTables}: A large-scale corpus of relational tables.
\newblock \emph{Proceedings of the ACM on Management of Data}, 1\penalty0
  (1):\penalty0 1--17, 2023.
\newblock \doi{10.1145/3588710}.
\newblock Article 30.

\bibitem[Jim{\'e}nez-Ruiz et~al.(2020{\natexlab{a}})Jim{\'e}nez-Ruiz,
  Hassanzadeh, Efthymiou, Chen, and Srinivas]{JimenezRuiz2020SemTab}
Ernesto Jim{\'e}nez-Ruiz, Oktie Hassanzadeh, Vasilis Efthymiou, Jiaoyan Chen,
  and Kavitha Srinivas.
\newblock {SemTab} 2019: Resources to benchmark tabular data to knowledge graph
  matching systems.
\newblock In \emph{The Semantic Web}, volume 12123 of \emph{Lecture Notes in
  Computer Science}, pages 514--530. Springer, 2020{\natexlab{a}}.
\newblock \doi{10.1007/978-3-030-49461-2_30}.

\bibitem[Jim{\'e}nez-Ruiz et~al.(2020{\natexlab{b}})Jim{\'e}nez-Ruiz,
  Hassanzadeh, Efthymiou, Chen, Srinivas, and
  Cutrona]{JimenezRuiz2020SemTabResults}
Ernesto Jim{\'e}nez-Ruiz, Oktie Hassanzadeh, Vasilis Efthymiou, Jiaoyan Chen,
  Kavitha Srinivas, and Vincenzo Cutrona.
\newblock Results of {SemTab} 2020.
\newblock In \emph{Proceedings of the Semantic Web Challenge on Tabular Data to
  Knowledge Graph Matching ({SemTab} 2020)}, volume 2775 of \emph{CEUR Workshop
  Proceedings}, pages 1--8, 2020{\natexlab{b}}.
\newblock URL \url{https://ceur-ws.org/Vol-2775/paper0.pdf}.

\bibitem[Jiomekong et~al.(2023)Jiomekong, Etoga, Foko, Tsague, Folefac, Kana,
  Sow, and Camara]{Jiomekong2023TSOTSA}
Azanzi Jiomekong, Cosmas Etoga, Brice Foko, Vadel Tsague, Martins Folefac,
  Sorel Kana, Mouhamadou~Mansour Sow, and Gaoussou Camara.
\newblock A large scale corpus of food composition tables.
\newblock In \emph{Proceedings of the Semantic Web Challenge on Tabular Data to
  Knowledge Graph Matching ({SemTab} 2022)}, volume 3320 of \emph{CEUR Workshop
  Proceedings}, pages 34--36, 2023.
\newblock URL \url{https://ceur-ws.org/Vol-3320/paper4.pdf}.

\bibitem[Korini et~al.(2023)Korini, Peeters, and Bizer]{Korini2022SOTAB}
Keti Korini, Ralph Peeters, and Christian Bizer.
\newblock {SOTAB}: The {WDC} {Schema.org} table annotation benchmark.
\newblock In \emph{Proceedings of the Semantic Web Challenge on Tabular Data to
  Knowledge Graph Matching ({SemTab} 2022)}, volume 3320 of \emph{CEUR Workshop
  Proceedings}, pages 14--19, 2023.
\newblock URL \url{https://ceur-ws.org/Vol-3320/paper1.pdf}.

\bibitem[Lehmberg and Bizer(2017)]{Lehmberg2017Stitching}
Oliver Lehmberg and Christian Bizer.
\newblock Stitching web tables for improving matching quality.
\newblock \emph{Proceedings of the VLDB Endowment}, 10\penalty0 (11):\penalty0
  1502--1513, 2017.
\newblock \doi{10.14778/3137628.3137657}.
\newblock URL \url{https://www.vldb.org/pvldb/vol10/p1502-lehmberg.pdf}.

\bibitem[Limaye et~al.(2010)Limaye, Sarawagi, and
  Chakrabarti]{Limaye2010WebTables}
Girija Limaye, Sunita Sarawagi, and Soumen Chakrabarti.
\newblock Annotating and searching web tables using entities, types and
  relationships.
\newblock \emph{Proceedings of the VLDB Endowment}, 3\penalty0 (1--2):\penalty0
  1338--1347, 2010.
\newblock \doi{10.14778/1920841.1921005}.
\newblock URL \url{https://www.cse.iitb.ac.in/~sunita/papers/vldb2010.pdf}.

\bibitem[Marzocchi et~al.(2022)Marzocchi, Cremaschi, Pozzi, Avogadro, and
  Palmonari]{Marzocchi2022MammoTab22Dataset}
Mattia Marzocchi, Marco Cremaschi, Riccardo Pozzi, Roberto Avogadro, and Matteo
  Palmonari.
\newblock {MammoTab} 22: A giant and comprehensive dataset for semantic table
  interpretation.
\newblock Zenodo, dataset, version 1.0, 2022.
\newblock URL \url{https://doi.org/10.5281/zenodo.7014472}.

\bibitem[Marzocchi et~al.(2023)Marzocchi, Cremaschi, Pozzi, Avogadro, and
  Palmonari]{Marzocchi2022MammoTab}
Mattia Marzocchi, Marco Cremaschi, Riccardo Pozzi, Roberto Avogadro, and Matteo
  Palmonari.
\newblock {MammoTab}: A giant and comprehensive dataset for semantic table
  interpretation.
\newblock In \emph{Proceedings of the Semantic Web Challenge on Tabular Data to
  Knowledge Graph Matching ({SemTab} 2022)}, volume 3320 of \emph{CEUR Workshop
  Proceedings}, pages 28--33, 2023.
\newblock URL \url{https://ceur-ws.org/Vol-3320/paper3.pdf}.

\bibitem[Mazurek et~al.(2023)Mazurek, Wiewel, and Kruit]{Mazurek2023Wikary}
Igor Mazurek, Berend Wiewel, and Benno Kruit.
\newblock {Wikary}: A dataset of {N}-ary {Wikipedia} tables matched to
  qualified {Wikidata} statements.
\newblock In \emph{Proceedings of the Semantic Web Challenge on Tabular Data to
  Knowledge Graph Matching ({SemTab} 2022)}, volume 3320 of \emph{CEUR Workshop
  Proceedings}, pages 20--27, 2023.
\newblock URL \url{https://ceur-ws.org/Vol-3320/paper2.pdf}.

\bibitem[{Qwen Team}(2024)]{QwenGGUF}
{Qwen Team}.
\newblock {Qwen2.5-0.5B-Instruct-GGUF}.
\newblock Hugging Face model repository, 2024.
\newblock URL \url{https://huggingface.co/Qwen/Qwen2.5-0.5B-Instruct-GGUF}.
\newblock Quantization Q4\_K\_M, revision
  \href{https://huggingface.co/Qwen/Qwen2.5-0.5B-Instruct-GGUF/tree/9217f5db79a29953eb74d5343926648285ec7e67}{\texttt{9217f5d}}.

\bibitem[Ritze and Bizer(2017)]{Ritze2017T2Dv2}
Dominique Ritze and Christian Bizer.
\newblock Matching web tables to {DBpedia} -- a feature utility study.
\newblock In \emph{Proceedings of the 20th International Conference on
  Extending Database Technology ({EDBT})}, pages 210--221, 2017.
\newblock \doi{10.5441/002/edbt.2017.20}.
\newblock URL \url{https://openproceedings.org/2017/conf/edbt/paper-148.pdf}.

\bibitem[Singh et~al.(2022)Singh, Aji, Singh, and
  Christodoulopoulos]{Singh2022REDTab}
Siffi Singh, Alham~Fikri Aji, Gaurav Singh, and Christos Christodoulopoulos.
\newblock A relation extraction dataset for knowledge extraction from web
  tables.
\newblock In \emph{Proceedings of the 29th International Conference on
  Computational Linguistics}, pages 2319--2327, Gyeongju, Republic of Korea,
  2022. International Committee on Computational Linguistics.
\newblock URL \url{https://aclanthology.org/2022.coling-1.203/}.

\bibitem[Vrande{\v{c}}i{\'{c}} and Kr{\"{o}}tzsch(2014)]{Vrandecic2014Wikidata}
Denny Vrande{\v{c}}i{\'{c}} and Markus Kr{\"{o}}tzsch.
\newblock {Wikidata}: A free collaborative knowledgebase.
\newblock \emph{Communications of the ACM}, 57\penalty0 (10):\penalty0 78--85,
  2014.
\newblock \doi{10.1145/2629489}.

\bibitem[Zhang(2017)]{Zhang2017TableMiner}
Ziqi Zhang.
\newblock Effective and efficient semantic table interpretation using
  {TableMiner+}.
\newblock \emph{Semantic Web}, 8\penalty0 (6):\penalty0 921--957, 2017.
\newblock \doi{10.3233/SW-160242}.

\end{thebibliography}
\end{document}